\documentclass[journal]{IEEEtran}

\usepackage{amsmath,amssymb,amsthm}
\usepackage{graphicx}
\usepackage{booktabs}
\usepackage{algorithm}
\usepackage{algpseudocode}
\usepackage{cite}
\usepackage{tikz}
\usetikzlibrary{positioning,arrows.meta,shapes.geometric,calc,decorations.pathreplacing}

\usepackage{pgfplots}
\usepackage{pgfplotstable}
\usepgfplotslibrary{polar}
\pgfplotsset{compat=1.18}
\usepackage[caption=false,font=footnotesize]{subfig}
\usepackage{xcolor}
\usepackage[hidelinks]{hyperref}
\usepackage{acronym}
\acrodef{MiLAC}{microwave linear analog computer}
\acrodef{RF}{radio frequency}
\acrodef{DAC}{digital-to-analog converter}
\acrodef{ADC}{analog-to-digital converter}
\acrodef{DoF}{degree of freedom}
\acrodefplural{DoF}[DoF]{degrees of freedom}

\newtheoremstyle{colonhead}{\topsep}{\topsep}{\itshape}{}{\bfseries}{:}{.5em}{}
\theoremstyle{colonhead}

\newtheorem{lemma}{\textbf{Lemma}}
\newtheorem{proposition}{\textbf{Proposition}}

\newtheorem{remark}{\textbf{Remark}}

\newcommand{\Am}{\mathbf{A}}
\newcommand{\Bm}{\mathbf{B}}
\newcommand{\Cm}{\mathbf{C}}
\newcommand{\Dm}{\mathbf{D}}
\newcommand{\Fm}{\mathbf{F}}
\newcommand{\Gm}{\mathbf{G}}
\newcommand{\Id}{\mathbf{I}}
\newcommand{\Jm}{\mathbf{J}}
\newcommand{\Km}{\mathbf{K}}
\newcommand{\Mm}{\mathbf{M}}
\newcommand{\Pm}{\mathbf{P}}
\newcommand{\Wm}{\mathbf{W}}
\newcommand{\Xm}{\mathbf{X}}
\newcommand{\Zm}{\mathbf{Z}}
\newcommand{\bv}{\mathbf{b}}
\newcommand{\cv}{\mathbf{c}}
\newcommand{\rv}{\mathbf{r}}
\newcommand{\ev}{\mathbf{e}}

\newcommand{\Aset}{\mathcal{A}}
\newcommand{\Hm}{\mathbf{H}}
\newcommand{\Qm}{\mathbf{Q}}
\newcommand{\Rm}{\mathbf{R}}
\newcommand{\Fmil}{\Fm_{\mathrm{MiLAC}}}
\newcommand{\av}{\mathbf{a}}
\newcommand{\gv}{\mathbf{g}}
\newcommand{\pvv}{\mathbf{p}}
\newcommand{\uv}{\mathbf{u}}

\newcommand{\vvv}{\mathbf{v}}
\newcommand{\wv}{\mathbf{w}}
\newcommand{\zerov}{\mathbf{0}}
\newcommand{\etav}{\boldsymbol{\eta}}
\newcommand{\Gammam}{\boldsymbol{\Gamma}}
\newcommand{\Sigmam}{\boldsymbol{\Sigma}}
\newcommand{\Thetam}{\boldsymbol{\Theta}}
\newcommand{\Psim}{\boldsymbol{\Psi}}
\newcommand{\TT}{\mathsf{T}}
\newcommand{\HH}{\mathsf{H}}
\newcommand{\Tr}{\operatorname{tr}}
\newcommand{\rank}{\operatorname{rank}}
\newcommand{\vecop}{\operatorname{vec}}
\newcommand{\Real}{\operatorname{Re}}
\newcommand{\Imag}{\operatorname{Im}}
\newcommand{\Mman}{\mathcal{M}}
\newcommand{\Tsp}{\mathcal{T}}
\newcommand{\Rmap}{\mathcal{R}}
\newcommand{\Iset}{\mathcal{I}}
\newcommand{\Oset}{\mathcal{O}}
\newcommand{\Cset}{\mathcal{C}}
\newcommand{\Eset}{\mathcal{E}}
\newcommand{\Gset}{\mathcal{G}}

\begin{document}

\title{Toward Drift-Tolerant Microwave Linear Analog Computer (MiLAC)-Aided Beamforming:\\ Exploiting Admittance Redundancy}
\author{Yuchen~Zhang, \emph{Member, IEEE}, Bruno~Clerckx, \emph{Fellow, IEEE}, and Tareq~Y.~Al-Naffouri, \emph{Fellow, IEEE}
\thanks{Y. Zhang and T. Y. Al-Naffouri are with the Electrical and Computer Engineering Program, Computer, Electrical and Mathematical Sciences and Engineering (CEMSE), King Abdullah University of Science and Technology (KAUST), Thuwal 23955-6900, Kingdom of Saudi Arabia (e-mail: \{yuchen.zhang, tareq.alnaffouri\}@kaust.edu.sa).}
\thanks{B. Clerckx is with the Department of Electrical and Electronic Engineering, Imperial College London, London, SW7 2AZ, U.K. (e-mail: b.clerckx@imperial.ac.uk).}
}
\maketitle

\begin{abstract}
A microwave linear analog computer (MiLAC) is a tunable microwave network that performs linear-algebra operations instantly, as signals propagate through it. Beamforming is such an operation, so a MiLAC can beamform in the analog domain with only as many radio-frequency chains as data streams. The beamformer it applies is set by the values of its tunable components, and existing designs assume that each component takes exactly its assigned value. In practice, these values drift with temperature, aging, and fabrication tolerance, and the beamformer drifts with them. This paper studies the resulting beamforming error and shows how to reduce it without additional hardware. This is possible because a MiLAC usually has more tunable components than are needed to produce a given beamformer, so many different component settings produce exactly the same one. These settings are not equally robust. The same drift perturbs the beamformer far more under some of them than under others. We derive this sensitivity to drift in closed form and propose an algorithm that searches the settings for a robust one while keeping the beamformer unchanged. We also show that a drift shared by all components connected to ground leaves an error that no setting can remove. In simulations of a MiLAC with $64$ antennas and $4$ data streams, the algorithm finds a setting more than an order of magnitude less sensitive to drift than the one a conventional design returns.
\end{abstract}


\section{Introduction}
\label{sec:intro}
\IEEEPARstart{S}{ixth-generation} wireless networks are expected to deploy antenna arrays with hundreds or thousands of elements \cite{Bjornson2025Gigantic,Larsson2014Massive}. At these sizes, fully-digital beamforming becomes prohibitive. It assigns one \ac{RF} chain to every antenna, each with its own high-resolution \ac{DAC} or \ac{ADC} and mixer, so its cost and power consumption grow linearly with the number of antennas. Part of the beamforming has consequently been moved from the digital to the analog domain. The established analog solution is hybrid beamforming, in which a low-dimensional digital beamformer is cascaded with an analog network of phase shifters \cite{ElAyach2014,Sohrabi2016}. It reduces the number of \ac{RF} chains, but three limitations persist. First, every entry of the analog beamformer is constrained to have constant modulus, which restricts the set of beamformers the network can realize. Second, the digital stage still combines the data streams at the symbol rate, computing a matrix-vector product per symbol, and the resulting weighted sums require high-resolution \acp{DAC}. Third, with the conventional phase-shifter network, exact reproduction of an arbitrary fully-digital beamformer is guaranteed only once the number of \ac{RF} chains reaches twice the number of data streams \cite{Sohrabi2016}.

A \ac{MiLAC} addresses these limitations by beamforming on a different physical principle \cite{Nerini2025AnalogI,Nerini2025AnalogII}. Signals applied at its ports propagate through reconfigurable admittance components and emerge linearly transformed. Changing the component values reprograms the transformation. A \ac{MiLAC} can thus carry out linear algebra directly in the analog domain, including matrix inversion at a complexity growing with the square rather than the cube of the matrix size \cite{Nerini2025AnalogI,Nerini2025AnalogII}. In a \ac{MiLAC}-aided transmitter, the \ac{RF} chains drive one group of ports and the antennas are connected to the remaining ones. The number of \ac{RF} chains then scales with the number of data streams rather than the number of antennas, and no symbol-rate digital processing is required. The \acp{DAC} can also operate at low resolution, since each carries one data symbol drawn from a finite constellation rather than a weighted sum of several \cite{Nerini2025AnalogII,Nerini2025Capacity}. Practical designs take the components to be lossless and reciprocal \cite{Nerini2025Capacity,Wu2026MiLAC}, which excludes active devices such as amplifiers and non-reciprocal ones such as circulators and isolators. Under this assumption, a single bound on the spectral norm characterizes the beamformers that a fully-connected \ac{MiLAC}, in which every pair of ports is joined by a tunable component, can realize. This set strictly includes the beamformers of a phase-shifter network with the same number of \ac{RF} chains \cite{Wu2026MiLAC}.

\ac{MiLAC}-aided beamforming has been studied along several lines \cite{Nerini2026Overview,Wei2026Gigantic}. The analog-computing framework of \cite{Nerini2025AnalogI,Nerini2025AnalogII} introduced the model, and the capacity analysis of \cite{Nerini2025Capacity} showed that a fully-connected MiLAC achieves the point-to-point multiple-input multiple-output (MIMO) capacity. Since the number of tunable components of that architecture grows quadratically with the number of antennas, the stem-connected architecture was proposed to reduce this growth to linear while remaining capacity-achieving \cite{Nerini2026Stem}. In the multiuser downlink, the authors of \cite{Wu2026MiLAC} characterized the set of realizable beamformers and developed sum-rate maximization algorithms, and lossless reciprocal architectures were studied independently in \cite{Fang2026Lossless}. The stem-connected design was then studied under bounded and discrete susceptances \cite{Zhang2026SCMiLAC}. A two-layer \ac{MiLAC} attains the fully digital sum-rate purely in the analog domain \cite{Zhou2026TwoLayer}, and the hybrid digital-\ac{MiLAC} design has been extended to wideband systems \cite{Peng2026OFDM}. Complementary efforts address channel estimation \cite{ZhangEstimation,ZhangQ2026CEBF}, physics-compliant modeling of mutual coupling \cite{Nerini2026Physics}, energy efficiency \cite{ZhangY2026EE}, lossy architectures \cite{Zhou2026Lossy}, radar sensing and direction-of-arrival estimation \cite{Liu2026Radar,ZhangY2026CRB}, over-the-air computation \cite{Wang2026AirComp}, simultaneous active and passive beamforming \cite{Nerini2026ActivePassive}, and implementations based on hybrid couplers and phase shifters \cite{Nerini2026Couplers}.

Apart from the closed-loop calibration of \cite{Wei2026Gigantic}, which mitigates admittance programming errors through pilot probing and error feedback, these works assume that every tunable admittance takes exactly the value the design assigns to it. In a lossless \ac{MiLAC} each tunable admittance is a susceptance, set by a device such as a varactor driven by a control voltage. Its realized value departs from the nominal one through temperature variation, aging, and fabrication tolerance \cite{Rebeiz2003MEMS,SpenceSoin1988}. We refer to this departure as drift. Deviations of this kind are known to degrade the beamforming of electronically tunable microwave surfaces \cite{Yang2023PhaseErr}, and analogous imperfections are a central concern in analog in-memory computing \cite{XuFaultFree2026}. Drift also differs from the quantization studied in \cite{Zhang2026SCMiLAC}. Quantization is a known restriction that the design can account for in advance, whereas drift is random, unknown, and appears after the design is fixed. Moreover, drift is more consequential in a \ac{MiLAC} than in an array of independently controlled elements. In a phase-shifter network or a reconfigurable intelligent surface, an error in one element perturbs one entry of the beamformer. In a \ac{MiLAC}, the beamformer is obtained from the inverse of a matrix assembled from all components at once, so the drift of a single susceptance perturbs every entry. To our knowledge, neither the degradation that drift causes in a \ac{MiLAC}-aided beamformer nor its mitigation without measuring the drift has been studied.

The \ac{MiLAC} architecture, however, offers a remedy that a phase-shifter network lacks. We call the beamformer that the \ac{MiLAC} must apply the target. To produce the target, the susceptances must satisfy two real conditions for each complex entry of the target, one for its real part and one for its imaginary part. A \ac{MiLAC} usually has more tunable components than conditions, and the surplus leaves \acp{DoF} that the target does not constrain. Many susceptance settings then produce exactly the same target, and we call each of them a realization of it. Realizations of the same target differ in how much a given drift perturbs the beamformer. Moving between them, which we call re-tuning, requires no additional hardware and leaves the beamformer unchanged.

\subsection{Contributions}
This paper studies drift in \ac{MiLAC}-aided beamforming and uses these \acp{DoF} to tolerate it. Its contributions are as follows.
\begin{itemize}
\item \textbf{Drift model and sensitivity metric:} We model drift on the tunable susceptances, since each susceptance is one device with its own tolerance. To first order, each component adds one term of rank at most one to the beamformer error, and we obtain the resulting mean squared error in closed form for any drift covariance. This error, which we call the drift sensitivity, depends on the realization and not only on the target, so re-tuning can reduce it.
\item \textbf{Admittance redundancy as a design resource:} We show that the realizations of a target form a manifold whose dimension, the admittance redundancy, is the number of tunable components in excess of the real conditions. This holds under a rank condition, which every configuration of Section~\ref{sec:numerics} satisfies. Moving along the manifold changes the drift sensitivity and leaves the beamformer unchanged. A more densely connected architecture has more redundancy, but each added component is also an additional source of drift.
\item \textbf{Drift-tolerant realization algorithm:} We propose an algorithm that minimizes the drift sensitivity over the realizations of the target. Each iteration takes a gradient step that leaves the beamformer unchanged to first order, then corrects the second-order error that the step leaves. Every iterate therefore realizes the target to a prescribed tolerance, and the sensitivity never increases. The gradient is available in closed form as a sum of outer products, which makes it cheaper to assemble by one order in the number of ports.
\item \textbf{Correlated drift and a fundamental limit:} We extend the sensitivity and its closed-form gradient to drift correlated across components. We then prove that a shift shared by all components connected to ground causes an error with a lower bound that depends on the target alone. Re-tuning therefore cannot remove the error caused by this shared part of the drift, whereas the error caused by the independent part remains reducible.
\end{itemize}

Numerical results show that, on a fully-connected \ac{MiLAC} with $64$ antennas and $4$ data streams, re-tuning lowers the drift sensitivity by more than an order of magnitude while the beamformer stays at the target. The gain grows with the admittance redundancy and then saturates. Re-tuning also keeps the beampattern close to its drift-free shape at drift levels where a realization chosen without regard to drift does not. A drift shared by all components, by contrast, leaves an error that re-tuning reduces but cannot remove.

\subsection{Paper Organization and Notation}
The remainder of this paper is organized as follows. Section~\ref{sec:model} presents the \ac{MiLAC} model, the drift model, and the design problem, and illustrates them on a two-port example. Section~\ref{sec:alg} characterizes the set of exact realizations, derives the closed-form gradient, and presents the algorithm. Section~\ref{sec:analysis} treats correlated drift and derives a lower bound on the error caused by a drift shared by all components connected to ground. Section~\ref{sec:numerics} reports the numerical results, and Section~\ref{sec:conclusion} concludes.

\emph{Notation:} Scalars, vectors, and matrices are written in lowercase, bold lowercase, and bold uppercase letters, respectively. Transpose, conjugate transpose, entrywise conjugate, inverse, and Moore--Penrose pseudoinverse are denoted by $(\cdot)^{\TT}$, $(\cdot)^{\HH}$, $(\cdot)^{*}$, $(\cdot)^{-1}$, and $(\cdot)^{\dagger}$. The trace, rank, spectral norm, and Frobenius norm are written $\Tr(\cdot)$, $\rank(\cdot)$, $\|\cdot\|_2$, and $\|\cdot\|_F$, $\|\cdot\|$ is the Euclidean norm of a vector, and $\langle\Xm,\mathbf{Y}\rangle_F\triangleq\Tr(\Xm^{\HH}\mathbf{Y})$ is the Frobenius inner product. $\lambda_{\max}(\cdot)$ denotes the largest eigenvalue of a Hermitian matrix and $\sigma_{\min}(\cdot)$ the smallest singular value. $\Real\{\cdot\}$ and $\Imag\{\cdot\}$ extract the real and imaginary parts and act entrywise on matrices, $\vecop(\cdot)$ stacks the columns of a matrix, $\ker(\cdot)$ is the null space, and $\mathbb{E}\{\cdot\}$ is expectation. $\Id$ is the identity matrix, $\zerov$ the zero vector or matrix, $\mathbf{1}$ the all-ones vector, and $\ev_k$ the $k$-th standard basis vector.

\section{System Model and Problem Formulation}
\label{sec:model}
In this section, we model the \ac{MiLAC}-aided transmitter and the drift of its components, formulate the design problem, and illustrate it on a two-port example.

\subsection{MiLAC Model}
\label{sec:milac}
\begin{figure}[t]
\centering
\subfloat[]{%
\begin{tikzpicture}[
    font=\scriptsize,
    >={Latex[length=1.4mm,width=1.1mm]},
    port/.style={circle, fill=black, inner sep=1.1pt},
    tadm/.style={draw, fill=white, inner sep=0pt, minimum width=4.6mm, minimum height=2.2mm},
    gndup/.pic={\draw (-0.11,0)--(0.11,0); \draw (-0.075,0.06)--(0.075,0.06); \draw (-0.04,0.12)--(0.04,0.12);},
    gnddn/.pic={\draw (-0.11,0)--(0.11,0); \draw (-0.075,-0.06)--(0.075,-0.06); \draw (-0.04,-0.12)--(0.04,-0.12);}
]
\node[port, label={[label distance=1.1mm]200:$1$}] (p1) at (0,1.1) {};
\node[port, label={[label distance=0.4mm]225:$2$}] (p2) at (0,0) {};
\node[port, label={[label distance=1.1mm]20:$3$}] (p3) at (4.2,1.1) {};
\node[port, label={[label distance=1.1mm]340:$4$}] (p4) at (4.2,0) {};
\draw[dashed, gray, rounded corners=2pt] (-0.55,-0.95) rectangle (4.75,1.95);
\node[gray, anchor=south west, inner sep=1.5pt] at (-0.55,1.98) {MiLAC};
\draw (p1) -- node[tadm, rotate=90] (b12) {} (p2);
\draw (p3) -- node[tadm, rotate=90] (b34) {} (p4);
\draw (p1) -- node[tadm] (b13) {} (p3);
\draw (p2) -- node[tadm] (b24) {} (p4);
\draw (p1) -- node[tadm, sloped, pos=0.26] (b14) {} (p4);
\draw (p2) -- node[tadm, sloped, pos=0.26] (b23) {} (p3);
\draw (p1) -- node[tadm, rotate=90, pos=0.55] (g1) {} (0,1.78) pic{gndup};
\draw (p3) -- node[tadm, rotate=90, pos=0.55] (g3) {} (4.2,1.78) pic{gndup};
\draw (p2) -- node[tadm, rotate=90, pos=0.55] (g2) {} (0,-0.68) pic{gnddn};
\draw (p4) -- node[tadm, rotate=90, pos=0.55] (g4) {} (4.2,-0.68) pic{gnddn};
\foreach \n in {b12,b34,b13,b24,b14,b23,g1,g2,g3,g4}{
  \draw[->, thin] ($(\n.center)+(-0.26,-0.17)$) -- ($(\n.center)+(0.26,0.17)$);}
\draw (p1) -- (-0.95,1.1);
\draw (p2) -- (-0.95,0);
\draw (p3) -- (5.15,1.1);
\draw (p4) -- (5.15,0);
\node[anchor=east, align=center] at (-1.0,0.55) {Input\\ ports};
\node[anchor=west, align=center] at (5.2,0.55) {Output\\ ports};
\end{tikzpicture}%
\label{fig:toy}}
\\
\subfloat[]{%
\begin{tikzpicture}[
    >={Latex[length=1.6mm,width=1.3mm]},
    font=\scriptsize,
    blk/.style={draw, thick, fill=gray!8, align=center, inner sep=2.5pt, minimum height=5mm}
]
\node (s1) at (0, 0.66) {$s_1$};
\node (sK) at (0, -0.66) {$s_K$};
\node[gray] at (0, 0.03) {$\vdots$};
\node[blk] (rf1) at (1.35, 0.66) {RF chain $1$};
\node[blk] (rfK) at (1.35, -0.66) {RF chain $K$};
\node[gray] at (1.35, 0.03) {$\vdots$};
\node[blk, fill=gray!16, minimum height=17mm, minimum width=23mm] (milac) at (3.85, 0) {MiLAC\\[1pt] $\Bm(\bv)$\\[1pt] $\Fm=[\Thetam]_{\Oset,\Iset}$};
\draw[->] (s1) -- (rf1);
\draw[->] (sK) -- (rfK);
\draw[->] (rf1.east) -- (milac.west |- rf1);
\draw[->] (rfK.east) -- (milac.west |- rfK);
\draw[->] (milac.east |- rf1) -- (5.6,0.66);
\draw[->] (milac.east |- rfK) -- (5.6,-0.66);
\node[gray] at (5.6, 0.03) {$\vdots$};
\draw[thick] (5.6,0.66) -- (5.6,0.86) (5.6,0.86) -- (5.47,1.06) -- (5.73,1.06) -- cycle;
\draw[thick] (5.6,-0.66) -- (5.6,-0.46) (5.6,-0.46) -- (5.47,-0.26) -- (5.73,-0.26) -- cycle;
\node[anchor=west, inner sep=1.5pt] at (5.75,0.72) {$1$};
\node[anchor=west, inner sep=1.5pt] at (5.75,-0.62) {$N$};
\node[align=center] (drift) at (3.85, -1.32) {Tunable susceptances $\bv=(b_c)_{c\in\Cset}$, subject to drift};
\draw[->, gray] (drift) -- (milac.south);
\end{tikzpicture}%
\label{fig:sys}}
\caption{\acs{MiLAC} and its use for beamforming: (a) a four-port fully-connected \acs{MiLAC}, in which each rectangle is a tunable admittance component, and (b) a \acs{MiLAC}-aided transmitter with $K$ data streams and $N$ transmit antennas. Here $s_1,\dots,s_K$ are the data symbols, and the susceptance matrix $\Bm(\bv)$ and the beamformer $\Fm$ are defined in \eqref{eq:Bb} and \eqref{eq:Fdef}.}
\label{fig:milac}
\end{figure}
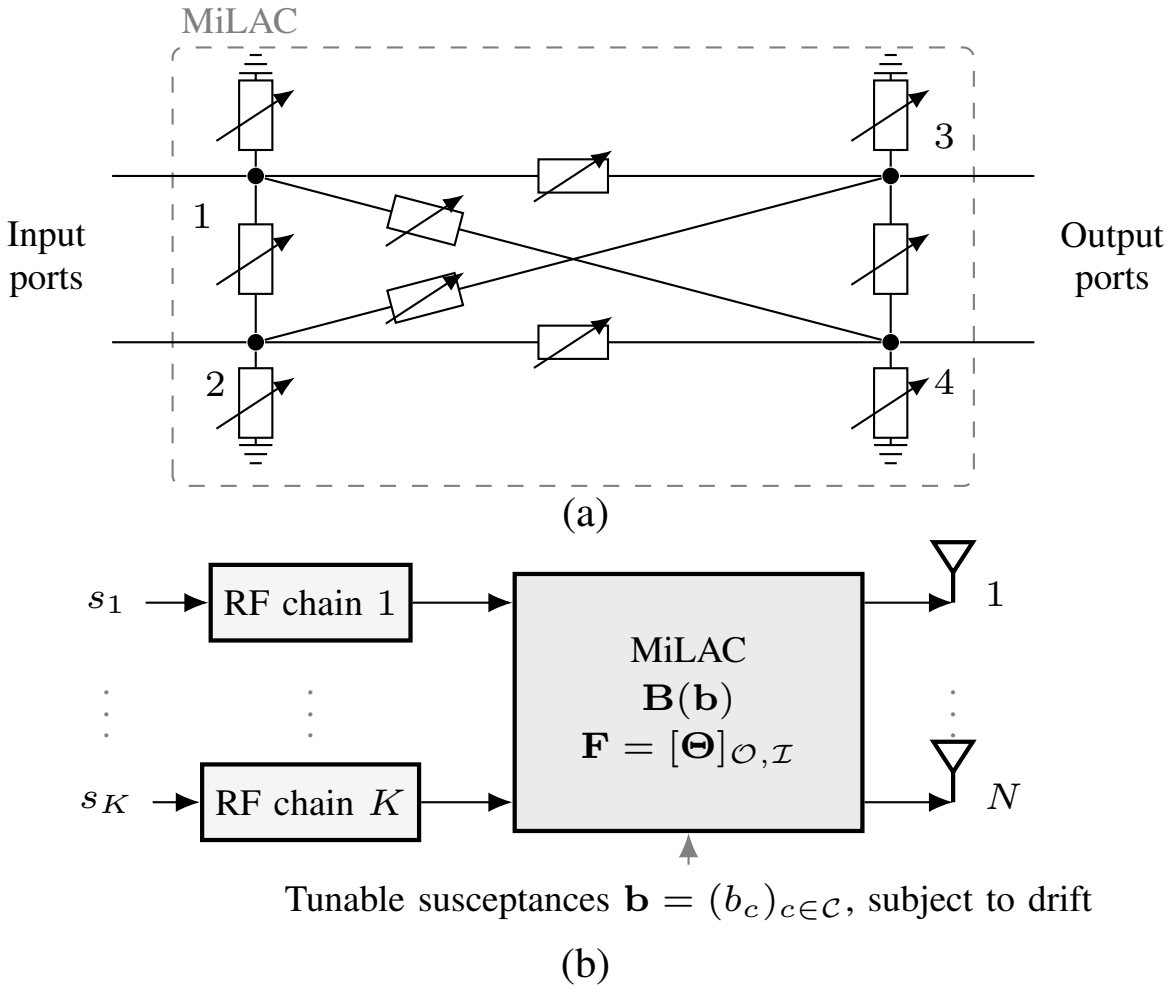

Consider a \ac{MiLAC} with $P$ ports, interconnected through tunable admittance components indexed by the set $\Cset$, with $N_C\triangleq|\Cset|$. The components are of two kinds \cite{Nerini2025AnalogI,Zhang2026SCMiLAC}. An inter-port component, indexed by $c\in\Eset$, connects a pair of ports $(m,n)$. A port-to-ground component, indexed by $c\in\Gset$, connects a port $k$ to ground. Thus $\Cset=\Eset\cup\Gset$ with $\Eset\cap\Gset=\emptyset$. Fig.~\ref{fig:toy} shows a four-port example, in which input signals are applied on two ports and the computed outputs are read on the other two.

The tunable admittance components may in general take arbitrary complex values, but a positive real part dissipates signal power and a negative one requires active devices \cite{Nerini2025AnalogI}. Similarly, a non-reciprocal component requires a circulator or an isolator. We therefore take every component lossless and reciprocal, as in \cite{Wu2026MiLAC,Zhang2026SCMiLAC}. The admittance of component $c\in\Cset$ then reduces to $Y_c=jb_c$, with $b_c\in\mathbb{R}$ its susceptance. We collect the susceptances into the design vector $\bv=(b_c)_{c\in\Cset}\in\mathbb{R}^{N_C}$.

Under these assumptions the network is described by a single real symmetric matrix, the \emph{susceptance matrix} $\Bm=\Bm^{\TT}\in\mathbb{R}^{P\times P}$. Earlier papers specify it entrywise \cite{Nerini2025AnalogI,Zhang2026SCMiLAC},
\begin{equation}
\label{eq:entrywise}
[\Bm]_{m,k}=
\begin{cases}
-b_{(m,k)}, & m\neq k,\\[1pt]
\displaystyle\sum_{p=1}^{P}b_{(p,k)}, & m=k,
\end{cases}
\end{equation}
where $b_{(m,k)}$ denotes the susceptance of the inter-port component on the pair $(m,k)$ and $b_{(k,k)}$ that of the port-to-ground component at port $k$. The sum runs over all $P$ ports, with $b_{(p,k)}$ read as zero when the architecture carries no component on the pair $(p,k)$. The entries of $\Bm$ are therefore not the tunable parameters: a diagonal entry sums the port-to-ground susceptance at that port and the susceptances of all inter-port components incident on it.

Because drift acts on the components rather than on the entries of $\Bm$, we express $\Bm$ directly as a function of the component susceptances. Grouping the contributions that \eqref{eq:entrywise} assigns to each component gives the equivalent form \cite{Zhang2026SCMiLAC}
\begin{equation}
\label{eq:Bb}
\Bm(\bv)=\sum_{c\in\Cset}b_c\Gammam_c,\qquad \Gammam_c=\vvv_c\vvv_c^{\TT},
\end{equation}
where $\vvv_c=\ev_m-\ev_n$ for an inter-port component $c\in\Eset$ on the pair $(m,n)$ and $\vvv_c=\ev_k$ for a port-to-ground component $c\in\Gset$ at port $k$, so each component contributes a rank-one symmetric outer product to $\Bm$. The two forms agree entry by entry. Raising the inter-port susceptance on $(m,n)$ by one unit lowers $[\Bm]_{m,n}$ and $[\Bm]_{n,m}$ by one. It also raises $[\Bm]_{m,m}$ and $[\Bm]_{n,n}$ by one. The change of $\Bm$ is therefore $(\ev_m-\ev_n)(\ev_m-\ev_n)^{\TT}$. Raising the port-to-ground susceptance at port $k$ by one unit raises $[\Bm]_{k,k}$ alone, a change of $\ev_k\ev_k^{\TT}$. We use \eqref{eq:Bb} throughout.

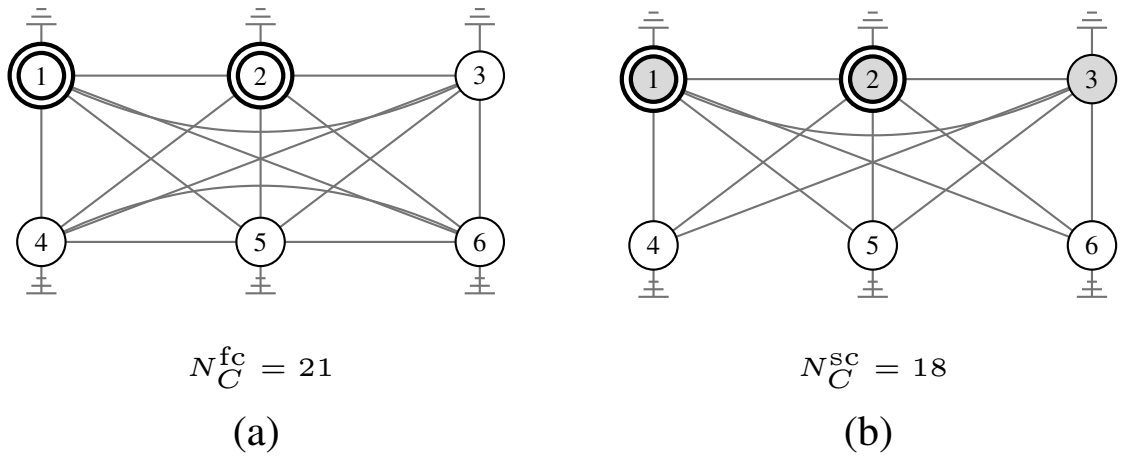
\begin{figure}[t]
\centering
\subfloat[]{%
\begin{tikzpicture}[font=\tiny,
  pt/.style={circle, draw, fill=white, inner sep=0pt, minimum size=3.2mm},
  rfp/.style={circle, draw, thick, double, double distance=0.9pt, fill=white, inner sep=0pt, minimum size=3.6mm},
  gnd/.pic={\draw[black!55] (-0.10,0)--(0.10,0); \draw[black!55] (-0.066,0.05)--(0.066,0.05); \draw[black!55] (-0.033,0.10)--(0.033,0.10);}]
\foreach \i/\x in {1/-1.45, 2/0, 3/1.45}{\coordinate (t\i) at (\x,0.55); \coordinate (b\i) at (\x,-0.55);}
\draw[black!55] (t1)--(t2) (t2)--(t3) (b1)--(b2) (b2)--(b3);
\draw[black!55] (t1) to[bend right=26] (t3);
\draw[black!55] (b1) to[bend left=26] (b3);
\foreach \i in {1,2,3}{\foreach \j in {1,2,3}{\draw[black!55] (t\i)--(b\j);}}
\foreach \i in {1,2,3}{%
  \draw[black!55] (t\i) -- ++(0,0.34); \begin{scope}[shift={($(t\i)+(0,0.34)$)}] \pic{gnd}; \end{scope}
  \draw[black!55] (b\i) -- ++(0,-0.34); \begin{scope}[shift={($(b\i)+(0,-0.34)$)}, rotate=180] \pic{gnd}; \end{scope}}
\node[rfp] at (t1) {1}; \node[rfp] at (t2) {2}; \node[pt] at (t3) {3};
\node[pt] at (b1) {4}; \node[pt] at (b2) {5}; \node[pt] at (b3) {6};
\node at (0,-1.38) {$N_C^{\mathrm{fc}}=21$};
\end{tikzpicture}%
\label{fig:arch-fc}}
\hfil
\subfloat[]{%
\begin{tikzpicture}[font=\tiny,
  pt/.style={circle, draw, fill=white, inner sep=0pt, minimum size=3.2mm},
  ctr/.style={circle, draw, fill=black!15, inner sep=0pt, minimum size=3.2mm},
  rfc/.style={circle, draw, thick, double, double distance=0.9pt, fill=black!15, inner sep=0pt, minimum size=3.6mm},
  gnd/.pic={\draw[black!55] (-0.10,0)--(0.10,0); \draw[black!55] (-0.066,0.05)--(0.066,0.05); \draw[black!55] (-0.033,0.10)--(0.033,0.10);}]
\foreach \i/\x in {1/-1.45, 2/0, 3/1.45}{\coordinate (t\i) at (\x,0.55); \coordinate (b\i) at (\x,-0.55);}
\draw[black!55] (t1)--(t2) (t2)--(t3);
\draw[black!55] (t1) to[bend right=26] (t3);
\foreach \i in {1,2,3}{\foreach \j in {1,2,3}{\draw[black!55] (t\i)--(b\j);}}
\foreach \i in {1,2,3}{%
  \draw[black!55] (t\i) -- ++(0,0.34); \begin{scope}[shift={($(t\i)+(0,0.34)$)}] \pic{gnd}; \end{scope}
  \draw[black!55] (b\i) -- ++(0,-0.34); \begin{scope}[shift={($(b\i)+(0,-0.34)$)}, rotate=180] \pic{gnd}; \end{scope}}
\node[rfc] at (t1) {1}; \node[rfc] at (t2) {2}; \node[ctr] at (t3) {3};
\node[pt] at (b1) {4}; \node[pt] at (b2) {5}; \node[pt] at (b3) {6};
\node at (0,-1.38) {$N_C^{\mathrm{sc}}=18$};
\end{tikzpicture}%
\label{fig:arch-sc}}
\caption{The two architectures on six ports. Each line is a tunable component, joining two ports or a port to ground. (a) Fully-connected, with $21$ components. (b) Stem-connected, which keeps only the inter-port components that touch one of the three central ports (shaded), $18$ components in total. In the transmitter of Section~\ref{sec:drift}, ports $1$ and $2$ (double ring) connect to the \acs{RF} chains and ports $3$ to $6$ to the antennas.}
\label{fig:arch}
\end{figure}

Two architectures recur below, shown in Fig.~\ref{fig:arch}. They differ only in which components are present. A fully-connected \ac{MiLAC} places one tunable component on every port pair and one from every port to ground, as in the four-port example of Fig.~\ref{fig:toy}, giving $N_C^{\mathrm{fc}}=\tfrac{P(P+1)}{2}$ \cite{Zhang2026SCMiLAC}. A stem-connected \ac{MiLAC} keeps fewer inter-port components \cite{Nerini2026Stem}. It designates $Q$ of the ports as central and keeps only the inter-port components that touch at least one central port, together with all port-to-ground components. This gives $N_C^{\mathrm{sc}}=P+Q(P-Q)+\tfrac{Q(Q-1)}{2}$ components in total.

To relate the susceptances to the signals at the ports, we use the scattering matrix of the network, which by microwave network theory is the Cayley transform of $\Bm(\bv)$ \cite{Nerini2025Capacity,Zhang2026SCMiLAC}. With $\Mm\triangleq Y_0\Id+j\Bm$, where $Y_0=1/Z_0$ is the reference admittance and $Z_0$ the reference impedance,
\begin{equation}
\label{eq:cayley}
\Thetam(\Bm)=(Y_0\Id+j\Bm)^{-1}(Y_0\Id-j\Bm)=2Y_0\Mm^{-1}-\Id,
\end{equation}
the second form following from $Y_0\Id-j\Bm=2Y_0\Id-\Mm$. As the scattering matrix of a lossless and reciprocal network, $\Thetam$ is unitary and symmetric \cite{Nerini2025Capacity},
\begin{equation}
\label{eq:props}
\Thetam^{\HH}\Thetam=\Id\ \ \text{(lossless)},\qquad
\Thetam^{\TT}=\Thetam\ \ \text{(reciprocal)}.
\end{equation}
Since $\Bm$ is symmetric, so are $\Mm$ and $\Mm^{-1}$, a fact used repeatedly below.

\subsection{MiLAC-Aided Beamforming and First-Order Drift Model}
\label{sec:drift}
A \ac{MiLAC} can serve as the analog beamformer of a multi-antenna transmitter \cite{Wu2026MiLAC,Zhang2026SCMiLAC}. In the \ac{MiLAC}-aided transmitter of Fig.~\ref{fig:sys}, $K$ ports are connected to the \ac{RF} chains, one per data stream, and the remaining $N$ ports to the transmit antennas, so the number of ports is $P=N+K$. For this use, the stem-connected architecture takes $Q=2K-1$ central ports, which include the $K$ \ac{RF} ports \cite{Zhang2026SCMiLAC}. Its number of components then becomes $N_C^{\mathrm{sc}}=K(2N+1)$. We collect the port indices into the sets $\Iset$ (\ac{RF} ports, $|\Iset|=K$) and $\Oset$ (antenna ports, $|\Oset|=N$), which partition the ports.

The physically realized analog beamformer is the block of $\Thetam$ that maps the \ac{RF} ports to the antenna ports, scaled by one half \cite{Nerini2025Capacity},
\begin{equation}
\label{eq:F}
\Fmil\triangleq\tfrac{1}{2}[\Thetam(\Bm)]_{\Oset,\Iset}\in\mathbb{C}^{N\times K},
\end{equation}
where $[\Zm]_{\Oset,\Iset}\triangleq\Pm_{\Oset}\Zm\Pm_{\Iset}^{\TT}$ is the submatrix of rows in $\Oset$ and columns in $\Iset$. Throughout the paper we work with
\begin{equation}
\label{eq:Fdef}
\Fm\triangleq2\Fmil=[\Thetam(\Bm)]_{\Oset,\Iset},
\end{equation}
which absorbs the factor of one half, as in \cite{Wu2026MiLAC}. We call $\Fm$ the beamformer. The selection matrices are
\begin{equation}
\label{eq:selmat}
\Pm_{\Oset}\triangleq[\ev_n]_{n\in\Oset}^{\TT}\in\mathbb{R}^{N\times P},\qquad
\Pm_{\Iset}\triangleq[\ev_k]_{k\in\Iset}^{\TT}\in\mathbb{R}^{K\times P},
\end{equation}
so that $\Pm_{\Oset}\Pm_{\Oset}^{\TT}=\Id_N$ and $\Pm_{\Iset}\Pm_{\Iset}^{\TT}=\Id_K$. The unitarity of $\Thetam$ \cite{Zhang2026SCMiLAC} then bounds the beamformer, $\|\Fm\|_2\le1$, since
\begin{equation}
\label{eq:Fbound}
\|\Fm\|_2=\big\|\Pm_{\Oset}\Thetam\Pm_{\Iset}^{\TT}\big\|_2
\le\|\Pm_{\Oset}\|_2\,\|\Thetam\|_2\,\|\Pm_{\Iset}^{\TT}\|_2=1,
\end{equation}
where the selection matrices have unit spectral norm by their orthonormal rows and $\|\Thetam\|_2=1$ by unitarity.

As described in Section~\ref{sec:intro}, each tunable susceptance departs from its nominal value through temperature variation, aging, and fabrication tolerance. Because each $b_c$ is one device with its own tolerance, we model drift on the component vector $\bv$ rather than on the entries of $\Bm$. To see how drift perturbs the beamformer, consider a susceptance perturbation $\delta\Bm=\delta\Bm^{\TT}$, which sends $\Mm\to\Mm+j\delta\Bm$. Factoring $\Mm$ out of the perturbed inverse and expanding in a Neumann series gives
\begin{equation}
\label{eq:neumann}
(\Mm+j\delta\Bm)^{-1}=\Mm^{-1}-j\Mm^{-1}\delta\Bm\Mm^{-1}+O(\|\delta\Bm\|_2^2),
\end{equation}
which converges for $\|\Mm^{-1}\delta\Bm\|_2<1$ \cite{HornJohnson2013}. Substituting into $\Thetam=2Y_0\Mm^{-1}-\Id$, selecting the $(\Oset,\Iset)$ block and applying \eqref{eq:Fdef} gives the first-order beamformer error
\begin{equation}
\label{eq:dF}
\delta\Fm=-2jY_0\big[\Mm^{-1}\delta\Bm\,\Mm^{-1}\big]_{\Oset,\Iset},
\end{equation}
which is linear in the drift $\delta\Bm$. All components drift at once, so writing the drift of component $c$ as a scalar $g_c$ gives $\delta\Bm=\sum_{c\in\Cset}g_c\Gammam_c$ and, by linearity of \eqref{eq:dF},
\begin{equation}
\label{eq:dFsum}
\delta\Fm=\sum_{c\in\Cset}g_c\Jm_c,\qquad
\Jm_c\triangleq-2jY_0\big[\Mm^{-1}\Gammam_c\Mm^{-1}\big]_{\Oset,\Iset}.
\end{equation}
Hence, the first-order beamformer error $\delta\Fm$ is a weighted sum of the component drifts $g_c$, in which the weight of component $c$ is the matrix $\Jm_c$. The matrix $\Jm_c$ captures how a drift of component $c$ propagates through the microwave network and distorts the beamformer. The following lemma shows that each $\Jm_c$ is an \emph{outer product}, that is, a matrix of the form $\mathbf{x}\mathbf{y}^{\TT}$ built from two vectors, and hence of rank at most one. This structure makes the gradient of Proposition~\ref{prop:grad} and the Jacobian of \eqref{eq:C} inexpensive to assemble.

\begin{lemma}[Per-component sensitivity]
\label{lem:Jc}
Define the component response $\wv_c\triangleq\Mm^{-1}\vvv_c\in\mathbb{C}^{P}$ and write $(\wv_c)_{\Oset}\triangleq\Pm_{\Oset}\wv_c$ and $(\wv_c)_{\Iset}\triangleq\Pm_{\Iset}\wv_c$ for its antenna-port and \ac{RF}-port parts. Then
\begin{equation}
\label{eq:Jc}
\Jm_c=-2jY_0\,(\wv_c)_{\Oset}(\wv_c)_{\Iset}^{\TT}\in\mathbb{C}^{N\times K},
\end{equation}
so $\rank(\Jm_c)\le1$, with equality when both parts are nonzero.
\end{lemma}

\begin{IEEEproof}
See Appendix~\ref{app:sens}.
\end{IEEEproof}

By \eqref{eq:Jc}, $\|\Jm_c\|_F=2Y_0\|(\wv_c)_{\Oset}\|\,\|(\wv_c)_{\Iset}\|$, so the norm of the error contributed by component $c$ factors into its coupling to the antenna ports and its coupling to the \ac{RF} ports.

Both factors collect \emph{transfer impedances}. The matrix $\Mm=Y_0\Id+j\Bm$ is the admittance matrix of the \ac{MiLAC} together with the $Y_0$ terminating each port. Its inverse $\Mm^{-1}$ is therefore the impedance matrix: entry $(a,b)$ is the voltage at port $a$ per ampere injected at port $b$. Reciprocity makes it symmetric. Component $c$ bridges the terminals encoded in $\vvv_c$, which is $\ev_m-\ev_n$ between ports $m$ and $n$ and $\ev_k$ from port $k$ to ground. Hence $\wv_c=\Mm^{-1}\vvv_c$ collects the transfer impedances between component $c$ and each port: $(\wv_c)_{\Oset}$ from component $c$ to the antennas, and $(\wv_c)_{\Iset}$ from the \ac{RF} ports to component $c$. Drift travels this path. A component drifting by $g_c$ is a susceptance $g_c$ appearing in parallel with it. The \ac{RF} input develops a voltage across component $c$, through the transfer impedance $(\wv_c)_{\Iset}$. The added susceptance then carries a current $jg_c$ times that voltage. To the rest of the network that is a current source across the terminals of component $c$. That current reaches the antennas through the transfer impedance $(\wv_c)_{\Oset}$. Equation \eqref{eq:Jc} multiplies the two, so a component with a small transfer impedance at either end contributes little whatever its drift, as the two-port example of Section~\ref{sec:toy} shows.

\subsection{Drift Sensitivity and the Design Problem}
\label{sec:problem}
We measure the effect of random drift by the mean squared beamformer error, given in closed form by Proposition~\ref{prop:S}.
\begin{proposition}[Drift sensitivity]
\label{prop:S}
Let the component drifts $\gv=(g_c)_{c\in\Cset}$ be zero mean with covariance matrix $\Sigmam_g=\mathbb{E}\{\gv\gv^{\TT}\}$. Then
\begin{equation}
\label{eq:general}
\mathbb{E}\{\|\delta\Fm\|_F^2\}=\Tr(\Sigmam_g\Gm),\qquad
[\Gm]_{a,c}=\Real\{\langle\Jm_a,\Jm_c\rangle_F\},
\end{equation}
and $\Gm$ is real symmetric positive semidefinite. In the independent and identically distributed (i.i.d.) case, $\Sigmam_g=\sigma^2\Id$, this reduces to $\mathbb{E}\{\|\delta\Fm\|_F^2\}=\sigma^2S(\bv)$ with
\begin{equation}
\label{eq:S}
S(\bv)\triangleq\sum_{c\in\Cset}\|\Jm_c\|_F^2
=4Y_0^2\sum_{c\in\Cset}\big\|(\wv_c)_{\Oset}\big\|^2\big\|(\wv_c)_{\Iset}\big\|^2 .
\end{equation}
\end{proposition}

\begin{IEEEproof}
See Appendix~\ref{app:sens}.
\end{IEEEproof}

The matrix $\Gm$ is the Gram matrix of the per-component sensitivities $\{\Jm_c\}_{c\in\Cset}$ under the real part of the Frobenius inner product. Its diagonal collects the per-component error powers $\|\Jm_c\|_F^2$, and its off-diagonal entries record whether the errors of two components add or cancel. The covariance matrix $\Sigmam_g$ weights these off-diagonal entries in \eqref{eq:general}. Distinct components are distinct physical devices, so we model their drifts as independent, which removes the off-diagonal entries from \eqref{eq:general}. A common variance across components then makes the drifts identically distributed. We adopt this i.i.d. case as the baseline throughout, and revisit correlated drift in Sections~\ref{sec:analysis} and~\ref{sec:res-corr}. We call $S(\bv)$, the mean squared first-order beamformer error per unit drift variance, the \emph{drift sensitivity}.

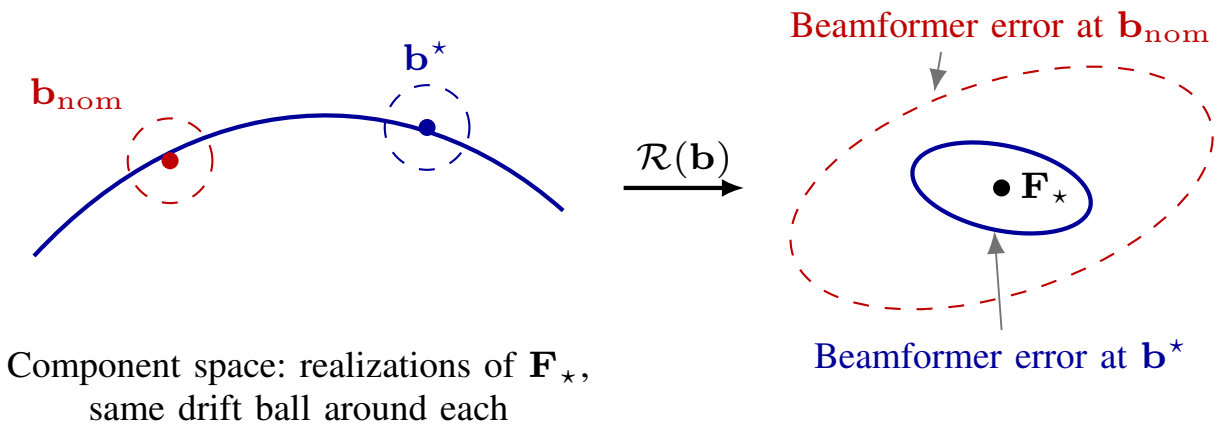
\begin{figure}[t]
\centering
\begin{tikzpicture}[>={Latex[length=1.5mm,width=1.2mm]}, font=\scriptsize,
   lead/.style={->, black!55, line width=0.35pt, shorten >=1pt}]
\draw[thick, blue!60!black] (-0.45,0.25) .. controls (0.60,1.38) and (2.00,1.48) .. (3.05,0.55);
\filldraw[red!75!black] (0.45,0.88) circle (1.4pt);
\draw[red!75!black, dashed] (0.45,0.88) circle (0.28);
\node[red!75!black, anchor=south east, inner sep=1pt] at (0.20,1.18) {$\bv_{\mathrm{nom}}$};
\filldraw[blue!60!black] (2.15,1.10) circle (1.4pt);
\draw[blue!60!black, dashed] (2.15,1.10) circle (0.28);
\node[blue!60!black, anchor=south, inner sep=1pt] at (2.15,1.44) {$\bv^{\star}$};
\node[anchor=north, align=center] at (1.30,-0.26) {Component space: realizations of $\Fm_\star$,\\ same drift ball around each};
\draw[->, thick] (3.45,0.70) -- node[above, inner sep=1.5pt]{$\Rmap(\bv)$} (4.25,0.70);
\draw[red!75!black, dashed, rotate around={18:(5.95,0.70)}] (5.95,0.70) ellipse (1.45 and 0.70);
\draw[blue!60!black, thick, rotate around={-12:(5.95,0.70)}] (5.95,0.70) ellipse (0.60 and 0.28);
\filldraw (5.95,0.70) circle (1.4pt);
\node[anchor=west, inner sep=1pt] at (6.03,0.70) {$\Fm_\star$};
\node[red!75!black, anchor=south, align=center, inner sep=1pt] at (5.95,1.62) {Beamformer error at $\bv_{\mathrm{nom}}$};
\draw[lead] (5.55,1.60) -- (5.50,1.30);
\node[blue!60!black, anchor=north, align=center, inner sep=1pt] at (5.95,-0.26) {Beamformer error at $\bv^{\star}$};
\draw[lead] (5.95,-0.24) -- (5.90,0.45);
\end{tikzpicture}
\caption{Admittance redundancy as a design resource. The curve collects the susceptance vectors that realize one target $\Fm_\star$ exactly, two of them shown: the nominal realization $\bv_{\mathrm{nom}}$ and a low-sensitivity realization $\bv^{\star}$. The same drift around each produces a larger beamformer error at $\bv_{\mathrm{nom}}$ than at $\bv^{\star}$.}
\label{fig:concept}
\end{figure}

It remains to see how the setting $\bv$ is chosen. In \ac{MiLAC}-aided beamforming, the analog beamformer is first chosen by an upstream design, for example one maximizing the sum-rate \cite{Wu2026MiLAC,Zhang2026SCMiLAC}. The susceptance values of the tunable admittance components that produce it must then be recovered \cite{Nerini2026Stem,Zhang2026SCMiLAC}, a step we refer to as \emph{realization}: given a target beamformer $\Fm_\star\in\mathbb{C}^{N\times K}$, find $\bv$ such that
\begin{equation}
\label{eq:Rmap}
\Rmap(\bv)\triangleq[\Thetam(\Bm(\bv))]_{\Oset,\Iset}=\Fm_\star.
\end{equation}
Meeting \eqref{eq:Rmap} amounts to solving $2NK$ real equations in the susceptances, one for the real part and one for the imaginary part of each of the $NK$ entries of $\Fm_\star$. We refer to these $2NK$ real equations as the \emph{target conditions}, and the architecture provides $N_C$ tunable susceptances to meet them. Whenever $N_C$ exceeds $2NK$, these conditions cannot pin down all $N_C$ susceptances. To first order, at least $N_C-2NK$ independent directions of component change then leave the realized beamformer unchanged. Under the rank condition introduced in Section~\ref{sec:manifold}, these directions are tangent to a continuum of exact realizations of the same target. They are the \acp{DoF} that the target conditions leave, and their number is the \emph{admittance redundancy} defined there. These \acp{DoF} are a design resource, because different realizations of the same target differ in their sensitivity to drift. Fig.~\ref{fig:concept} illustrates this with two realizations that both satisfy \eqref{eq:Rmap}: the nominal realization $\bv_{\mathrm{nom}}$ that a drift-agnostic design returns, and a realization $\bv^{\star}$ selected for low drift sensitivity. A departure from the assigned values propagates differently to the beamformer at each, so the same drift produces errors of different mean square.

Formally, fix a target $\Fm_\star\in\mathbb{C}^{N\times K}$ with $\|\Fm_\star\|_2\le1$, the spectral bound imposed by \eqref{eq:Fbound}, and assume it is realizable on the architecture considered. Realizability across architectures, and how a feasible point is obtained, are collected in Remark~\ref{rem:init}. Among all component settings that realize it exactly, we seek the one of smallest drift sensitivity,
\begin{equation}
\label{eq:P}
\text{(P)}\qquad \min_{\bv\in\mathbb{R}^{N_C}}\ S(\bv)
\quad\text{s.t.}\quad \Rmap(\bv)=\Fm_\star .
\end{equation}
We note two features of \eqref{eq:P}. First, by Proposition~\ref{prop:S} the objective is exactly the first-order mean squared beamformer error per unit drift variance. Second, the constraint is exact realization, so the beamformer stays at the target. Section~\ref{sec:analysis} replaces $S(\bv)$ by $\Tr(\Sigmam_g\Gm)$ to cover correlated drift.

\subsection{A Two-Port Toy Example}
\label{sec:toy}
We first examine the smallest \ac{MiLAC} with redundancy, for which the drift sensitivity has a closed form. Take $N=K=1$, so $P=2$ ports, $\Iset=\{1\}$ driven by the single \ac{RF} chain and $\Oset=\{2\}$ carrying the single antenna. Fully connected, it has $N_C=3$ components: the port-to-ground susceptances $b_1\triangleq b_{(1,1)}$ and $b_2\triangleq b_{(2,2)}$ and the inter-port susceptance $b_{12}\triangleq b_{(1,2)}$ of \eqref{eq:entrywise}. A scalar target $F_\star$ with $|F_\star|\le1$ imposes $2NK=2$ conditions, which leaves one \ac{DoF}.

To obtain $S$ in closed form, write $\Am=\Mm^{-1}$ with entries $a_{11}$, $a_{12}=a_{21}$, and $a_{22}$. Each component response of Lemma~\ref{lem:Jc} then has two entries, its transfer impedances $(\wv_c)_{\Iset}$ at the \ac{RF} port and $(\wv_c)_{\Oset}$ at the antenna port in the sense of Section~\ref{sec:drift}: $\wv_1=\Am\ev_1=[a_{11},a_{21}]^{\TT}$ for the port-to-ground component at port~$1$, $\wv_2=\Am\ev_2=[a_{21},a_{22}]^{\TT}$ for that at port~$2$, and $\wv_{12}=\Am(\ev_1-\ev_2)=[a_{11}-a_{21},\,a_{21}-a_{22}]^{\TT}$ for the inter-port component. For instance, $a_{11}$ is the voltage across the port-to-ground component at port~$1$ per unit current from the \ac{RF} chain, and $a_{21}$ is the voltage that this current produces at the antenna port. Each term of \eqref{eq:S} multiplies the squared magnitudes of the two entries of one component, so
\begin{equation}
\begin{aligned}S=4Y_0^2\big(&|a_{21}|^2|a_{11}|^2+|a_{22}|^2|a_{21}|^2\\&+|a_{21}-a_{22}|^2|a_{11}-a_{21}|^2\big).\end{aligned}\notag
\end{equation}
By \eqref{eq:cayley} and \eqref{eq:Fdef}, the realized beamformer is $F=2Y_0a_{21}$, so the target fixes $a_{21}=F_\star/(2Y_0)$. It leaves free $a_{11}$ and $a_{22}$, the voltage each port develops under a unit current injected at that port. The sensitivity is therefore a property of the realization and not of the beamformer alone.

\begin{figure}[t]
\centering
\begin{tikzpicture}
\begin{axis}[
    width=0.97\linewidth, height=4.5cm,
    xlabel={Inter-port susceptance $b_{12}$}, ylabel={Drift sensitivity},
    xmin=0.612, xmax=7.469, ymin=0, ymax=1.62,
    xtick={1,2,3,4,5,6,7},
    grid=both, grid style={black!12},
    legend style={font=\scriptsize, at={(0.5,0.81)}, anchor=south, draw=black!30, legend columns=3, column sep=0.18cm},
    legend cell align={left},
    tick label style={font=\scriptsize}, label style={font=\small},
    every axis plot/.append style={line width=0.8pt}
]
\addplot[blue, no marks] table[x=b12, y=S] {data/toy.dat};
\addlegendentry{$S$}
\addplot[teal!70!black, densely dashed, no marks] table[x=b12, y=Sg] {data/toy.dat};
\addlegendentry{Port-to-ground part}
\addplot[orange!85!black, dotted, no marks] table[x=b12, y=Se] {data/toy.dat};
\addlegendentry{Inter-port part}
\end{axis}
\end{tikzpicture}
\caption{Drift sensitivity of the two-port \acs{MiLAC} of Section~\ref{sec:toy} ($N=K=1$, $N_C=3$, $Y_0=1$) against the inter-port susceptance $b_{12}$, with $b_1$ and $b_2$ set by the target $F_\star=0.8e^{j\pi/4}$ at each $b_{12}$. The dashed and dotted curves are the port-to-ground and inter-port parts of $S$.}
\label{fig:twoport}
\end{figure}
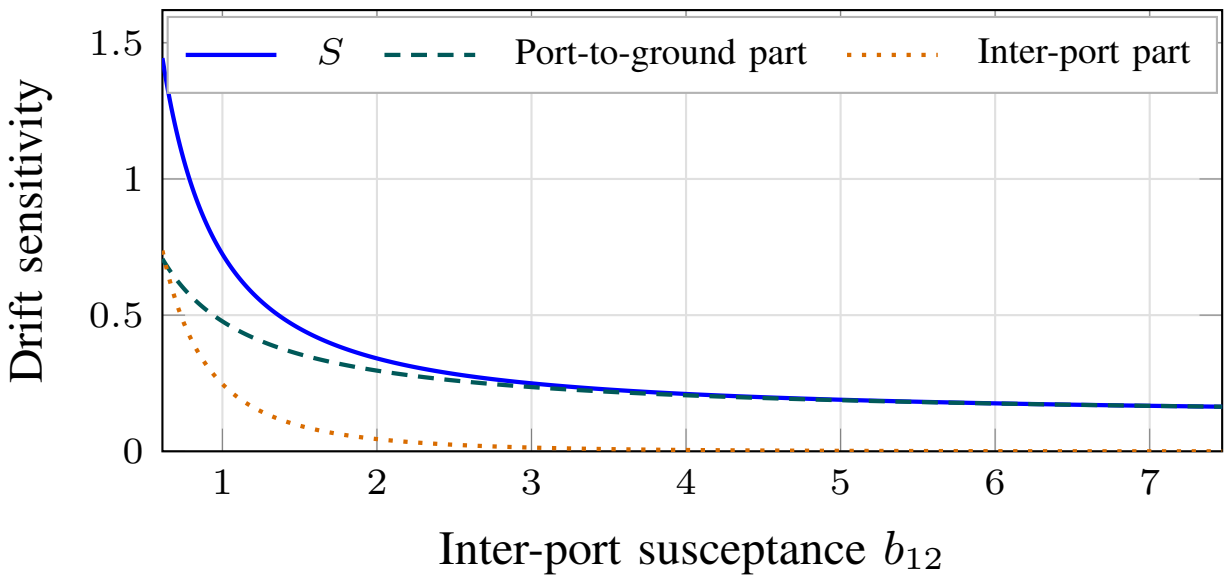

To find the realizations of $F_\star$, fix the inter-port susceptance $b_{12}$, which uses up the one \ac{DoF}, and solve the target $a_{21}=F_\star/(2Y_0)$ for $b_1$ and $b_2$, one complex equation in two real unknowns. For $P=2$, \eqref{eq:entrywise} gives $\Bm$ the diagonal entries $\beta_i\triangleq b_i+b_{12}$, the total susceptance at port $i$, and the off-diagonal entries $-b_{12}$. Inverting the $2\times2$ matrix $\Mm=Y_0\Id+j\Bm$ gives $a_{21}=jb_{12}/\det\Mm$ with $\det\Mm=(Y_0+j\beta_1)(Y_0+j\beta_2)+b_{12}^2$. The target therefore holds exactly when $\det\Mm=2jY_0b_{12}/F_\star$, whose imaginary and real parts fix $\beta_1+\beta_2$ and $\beta_1\beta_2$, respectively. Two numbers of known sum and product are the roots of a quadratic,
\begin{equation}
\begin{aligned}
&\beta^2-\sigma\beta+\rho=0,\qquad \sigma=2b_{12}\cos\phi/|F_\star|,\\
&\rho=Y_0^2+b_{12}^2-2Y_0b_{12}\sin\phi/|F_\star|,
\end{aligned}
\label{eq:toyquad}
\end{equation}
where $\phi\triangleq\arg F_\star$, and then $b_i=\beta_i-b_{12}$. Both roots are set by $b_{12}$, and together with $b_{12}$ they determine $\Bm$, hence $\Am$ and $S$. Swapping the two roots swaps $a_{11}$ and $a_{22}$, which leaves $a_{21}$ and $S$ unchanged. The sensitivity is therefore a function of $b_{12}$ alone. Since a susceptance is real, the target is realizable exactly where \eqref{eq:toyquad} has real roots, that is, where $\sigma^2\ge4\rho$. The two roots coincide at the ends of that range, where $b_1=b_2$. For $F_\star=0.8e^{j\pi/4}$ and $Y_0=1$ the range is $0.612\le b_{12}\le7.469$, and Fig.~\ref{fig:twoport} sweeps it: $S$ falls monotonically by a factor of $8.8$, from $1.444$ at $b_1=b_2=-0.071$ to $0.164$ at $b_1=b_2=-0.867$.

To see why $S$ falls, note that $S$ is symmetric in $\beta_1$ and $\beta_2$, so it depends only on their sum and product, which \eqref{eq:toyquad} sets in terms of $b_{12}$. This gives
\begin{equation}
S=\alpha_0+\frac{\alpha_1}{b_{12}}+\frac{\alpha_2}{b_{12}^2},\notag
\end{equation}
with $\alpha_0=|F_\star|^2(2\cos\phi-|F_\star|)^2/(2Y_0^2)$, $\alpha_1=|F_\star|^2\sin\phi\,(2\cos\phi-|F_\star|)/Y_0$, and $\alpha_2=|F_\star|^2|1-F_\star|^2$. For the target above all three coefficients are positive, so $S$ falls monotonically as $b_{12}$ grows. Between the two ends of this range the target holds $|a_{21}|=|F_\star|/(2Y_0)$ at $0.4$, while $|a_{11}|$ and $|a_{22}|$ go from $0.74$ to $0.36$ and $|a_{11}-a_{21}|$ and $|a_{21}-a_{22}|$ from $0.66$ to $0.07$. Every transfer impedance the target does not fix is therefore smaller at the low-sensitivity end. Both parts of $S$ fall, the port-to-ground part (the first two terms) from $0.71$ to $0.16$ and the inter-port part from $0.74$ to $1.0\times10^{-4}$. The inter-port part drops furthest because both of its transfer impedances are free to shrink, whereas each port-to-ground term keeps one pinned at $|a_{21}|$. These two shrink ninefold, so the product of their squares drops by nearly four orders of magnitude.

The monotone fall does not hold for every target. When $\alpha_1<0$, $S$ is smallest at $b_{12}=-2\alpha_2/\alpha_1$, which can lie inside the realizable range, for instance at $b_{12}=2.86$ within $0.28\le b_{12}\le6.79$ for $F_\star=0.5e^{j11\pi/18}$. In a larger network $d>1$, so fixing one susceptance still leaves $d-1$ \acp{DoF}, and $S$ need not be monotone in any single susceptance. Section~\ref{sec:alg} therefore searches over all realizations for one of low sensitivity.

\section{The Drift-Tolerant Realization Algorithm}
\label{sec:alg}
In this section, we develop an algorithm for Problem~\eqref{eq:P}. Since the eigenvalues of $j\Bm(\bv)$ are purely imaginary, $\Mm=Y_0\Id+j\Bm(\bv)$ is nonsingular for every $\bv$, so $S(\bv)$ and $\Rmap(\bv)$ are infinitely differentiable. The problem is nonconvex, however, because its feasible set, a level set of the nonlinear map $\Rmap$, is not convex in general. Already in the two-port example of Section~\ref{sec:toy}, this set is a closed curve, because the two roots of \eqref{eq:toyquad} meet at both ends of the realizable range. We therefore seek a local minimum by descent, keeping the beamformer realized by every iterate within a prescribed tolerance $\tau>0$ of the target. Each iteration takes a steepest-descent step in a direction that leaves the realized beamformer unchanged to first order, and then corrects the second-order departure from the target that the step leaves. This is the projected-gradient, or Riemannian gradient descent, method for optimization on a manifold \cite{AbsilBook2008,BoumalBook2023}. It requires three quantities, each obtained in closed form below: the gradient of the sensitivity, the orthogonal projector onto the tangent space of the feasible set, and the correction that restores $\Rmap(\bv)=\Fm_\star$.

\subsection{The Realization Manifold and Its Tangent Space}
\label{sec:manifold}
The feasible set of \eqref{eq:P} collects all realizations of the target, that is, all solutions of \eqref{eq:Rmap},
\begin{equation}
\label{eq:manifold}
\Mman(\Fm_\star)=\{\bv\in\mathbb{R}^{N_C}:\Rmap(\bv)=\Fm_\star\}.
\end{equation}
To find the directions along which a realization can move within this set, consider re-tuning the susceptances from $\bv$ to $\bv+\etav$, where $\etav=(\eta_c)_{c\in\Cset}\in\mathbb{R}^{N_C}$ collects the change applied to each component. Like the drift $\gv$ of \eqref{eq:dFsum}, $\etav$ perturbs $\bv$, but it is applied deliberately by the designer rather than arising after the design is fixed. Both act on the beamformer through the same matrices $\Jm_c$, so the same quantities determine the sensitivity metric of Section~\ref{sec:problem} and the algorithm developed here. Expanding $\Rmap$ to first order in $\etav$ and using \eqref{eq:dFsum},
\begin{equation}
\label{eq:DR}
\Rmap(\bv+\etav)=\Rmap(\bv)+\sum_{c\in\Cset}\eta_c\Jm_c+O(\|\etav\|^2).
\end{equation}
Each $\Jm_c$ is therefore the partial derivative $\partial\Rmap/\partial b_c$ at $\bv$, and the derivative of $\Rmap$ at $\bv$ is the linear map $\etav\mapsto\sum_{c\in\Cset}\eta_c\Jm_c$. Stacking the real and imaginary parts of each $\Jm_c$ into one real vector,
\begin{equation}
\label{eq:C}
\cv_c\triangleq\begin{bmatrix}\Real\{\vecop(\Jm_c)\}\\ \Imag\{\vecop(\Jm_c)\}\end{bmatrix}\in\mathbb{R}^{2NK},
\quad \Cm(\bv)\triangleq[\cv_c]_{c\in\Cset},
\end{equation}
expresses this map as the real realization Jacobian $\Cm(\bv)\in\mathbb{R}^{2NK\times N_C}$. Since $\Cm(\bv)$ has $2NK$ rows, its rank is at most $2NK$. We call the full-rank case, $\rank(\Cm(\bv))=2NK$, \emph{submersivity}, since it states that $\Rmap$ is a submersion at $\bv$ \cite{BoumalBook2023}. We assume it unless stated otherwise, and it held at every configuration tested in Section~\ref{sec:numerics}. Under submersivity, $\Mman(\Fm_\star)$ is a smooth embedded submanifold of $\mathbb{R}^{N_C}$ near $\bv$ \cite{BoumalBook2023}, which we call the \emph{realization manifold}, and its tangent space at $\bv$ is
\begin{equation}
\label{eq:tangent}
\Tsp_{\bv}=\ker(\Cm(\bv)),
\end{equation}
and the \emph{admittance redundancy} is its dimension,
\begin{equation}
\label{eq:redund}
d\triangleq\dim(\Tsp_{\bv})=N_C-\rank(\Cm(\bv)).
\end{equation}
A re-tuning $\etav$ along $\Tsp_{\bv}=\ker(\Cm(\bv))$ is exactly one that leaves the realized beamformer $\Rmap(\bv)$ unchanged to first order. The admittance redundancy $d$ is the number of linearly independent such directions.

The redundancy of an architecture, identified with its component set $\Cset$, follows from \eqref{eq:redund}. Every architecture satisfies $d\ge N_C-2NK$, with equality under submersivity. If submersivity fails at some $\bv$, then $d>N_C-2NK$ there, so the expressions below are lower bounds on the redundancy. Substituting $N_C^{\mathrm{fc}}=P(P+1)/2$ of Section~\ref{sec:milac} with $P=N+K$, and $N_C^{\mathrm{sc}}=K(2N+1)$ of Section~\ref{sec:drift}, gives, for the fully-connected architecture,
\begin{align}
\label{eq:dfc}
d_{\mathrm{fc}}&=\frac{(N+K)(N+K+1)}{2}-2NK \nonumber\\
&=\frac{(N-K)^2+N+K}{2},
\end{align}
and for the stem-connected architecture,
\begin{equation}
\label{eq:dsc}
d_{\mathrm{sc}}=K(2N+1)-2NK=K.
\end{equation}
For a fixed number of data streams $K$, the fully-connected redundancy grows quadratically with the number of antennas $N$, whereas the stem-connected one equals $K$ for every $N$.

\begin{remark}[Non-monotonicity]
\label{rem:monotone}
Adding components to an architecture has two opposing effects on the sensitivity attainable at a fixed target. Consider two architectures with component sets $\Cset\subset\Cset'$. On one hand, the added components enlarge the admittance redundancy, and with it the feasible set of \eqref{eq:P}. Every realization on $\Cset$ is also a realization on $\Cset'$ once the added components are set to zero susceptance, since by \eqref{eq:Bb} such components leave $\Bm$ unchanged. On the other hand, every added component is itself subject to drift. By \eqref{eq:S}, the objective on $\Cset'$ carries one extra term $\|\Jm_c\|_F^2$ for each $c\in\Cset'\setminus\Cset$. This term is present even when that component is set to zero susceptance, and by Lemma~\ref{lem:Jc} it is strictly positive unless $(\wv_c)_{\Oset}=\zerov$ or $(\wv_c)_{\Iset}=\zerov$. A more densely connected architecture therefore does not necessarily attain a lower sensitivity. We do not determine which effect dominates in general, and Section~\ref{sec:res-sweep} reports a chain of architectures along which the attained sensitivity is not monotone.
\end{remark}

\subsection{Closed-Form Sensitivity Gradient}
\label{sec:grad}
Each iteration needs the gradient of $S$ with respect to $\bv$. Proposition~\ref{prop:grad} gives it in closed form.
\begin{proposition}[Sensitivity gradient]
\label{prop:grad}
Abbreviate $\Am\triangleq\Mm^{-1}$, which is complex symmetric, and let $\wv_c=\Am\vvv_c$ as in Lemma~\ref{lem:Jc}. Let $\widehat{\wv}_{c,\Oset}\triangleq\Pm_{\Oset}^{\TT}\Pm_{\Oset}\wv_c$ keep the antenna-port entries of $\wv_c$ and set the others to zero, and let $\widehat{\wv}_{c,\Iset}\triangleq\Pm_{\Iset}^{\TT}\Pm_{\Iset}\wv_c$ keep its \ac{RF}-port entries. Then $S(\bv)$ is differentiable and
\begin{equation}
\label{eq:gradB}
\nabla_{\Bm}S=8Y_0^2\sum_{c\in\Cset}\Imag\{\Psim_c\},
\end{equation}
where each $\Psim_c$ is the sum of two outer products,
\begin{equation}
\label{eq:psirank1}
\Psim_c \!=\! \big\|(\wv_c)_{\Iset}\big\|^2\,\wv_c\big(\Am\widehat{\wv}_{c,\Oset}^{*}\big)^{\TT}
\!+\!\big\|(\wv_c)_{\Oset}\big\|^2\big(\Am\widehat{\wv}_{c,\Iset}^{*}\big)\wv_c^{\TT}.
\end{equation}
Equivalently, with $\Wm_c\triangleq\widehat{\wv}_{c,\Oset}\widehat{\wv}_{c,\Iset}^{\TT}$,
\begin{equation}
\label{eq:compact}
\Psim_c=\Am\big(\Gammam_c\Am\Wm_c^{\HH}+\Wm_c^{\HH}\Am\Gammam_c\big)\Am.
\end{equation}
The gradient with respect to $\bv$ follows as
\begin{equation}
\label{eq:gradb}
[\nabla_{\bv}S]_c=\langle\nabla_{\Bm}S,\Gammam_c\rangle_F=\vvv_c^{\TT}(\nabla_{\Bm}S)\vvv_c .
\end{equation}
\end{proposition}

\begin{IEEEproof}
See Appendix~\ref{app:grad}.
\end{IEEEproof}

The two forms are equal, but \eqref{eq:psirank1} is cheaper to evaluate. In \eqref{eq:compact}, $\Wm_c$ carries $\Jm_c/(-2jY_0)$ in its $(\Oset,\Iset)$ block and vanishes elsewhere. Both matrices between the outer copies of $\Am$ in \eqref{eq:compact}, $\Gammam_c=\vvv_c\vvv_c^{\TT}$ by \eqref{eq:Bb} and $\Wm_c$, have rank at most one, which reduces \eqref{eq:compact} to the two outer products of \eqref{eq:psirank1}. Each outer product needs only one matrix-vector product with $\Am$, whereas \eqref{eq:compact} needs matrix-matrix products. Section~\ref{sec:complexity} quantifies the difference in cost.

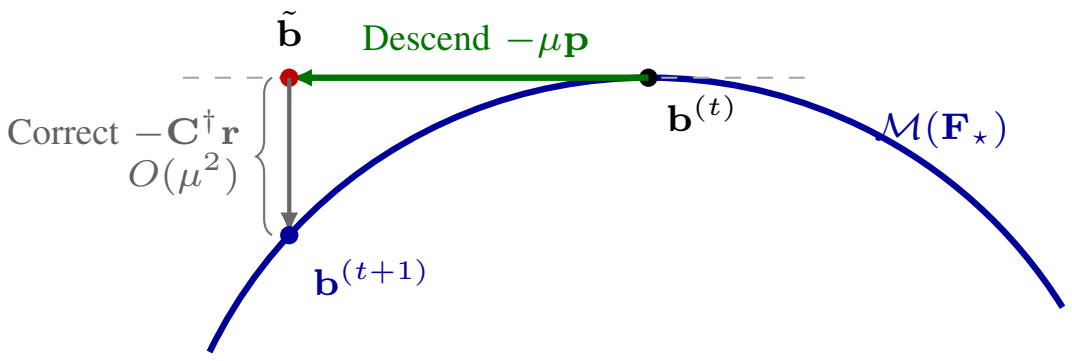
\begin{figure}[t]
\centering
\begin{tikzpicture}[>={Latex[length=1.5mm,width=1.2mm]}, font=\scriptsize, scale=1.9]
  \draw[blue!60!black, very thick] ([shift={(0,-1.5)}]154:1.7) arc[start angle=154,end angle=32,radius=1.7];
  \node[blue!60!black, anchor=west] at (0.72,0.02) {$\Mman(\Fm_\star)$};
  \draw[black!35,dashed] (-1.62,0.2)--(0.55,0.2);
  \coordinate (b) at (0,0.2);
  \filldraw (b) circle(0.8pt);
  \node[anchor=north west, inner sep=1.5pt] at (0.03,0.17) {$\bv^{(t)}$};
  \coordinate (bt) at (-1.25,0.2);
  \draw[green!45!black,->,very thick] (b)--(bt);
  \node[green!45!black,anchor=south, inner sep=2pt] at (-0.60,0.23) {Descend $-\mu\pvv$};
  \filldraw[red!75!black] (bt) circle(0.8pt);
  \node[anchor=south, inner sep=2.5pt] at (-1.25,0.26) {$\tilde\bv$};
  \coordinate (bn) at (-1.25,-0.348);
  \draw[black!60,->,thick] (bt)--(bn);
  \filldraw[blue!60!black] (bn) circle(0.8pt);
  \node[blue!60!black,anchor=north west, inner sep=1.5pt] at (-1.20,-0.40) {$\bv^{(t+1)}$};
  \draw[decorate,decoration={brace,amplitude=3pt},black!55] (-1.31,-0.348)--(-1.31,0.2);
  \node[black!62,anchor=east, align=right, inner sep=2pt] at (-1.38,-0.06) {Correct $-\Cm^{\dagger}\rv$\\ $O(\mu^2)$};
\end{tikzpicture}
\caption{One iteration of Algorithm~\ref{alg:main}. From an iterate $\bv^{(t)}$ that realizes $\Fm_\star$, the step $-\mu\pvv$ along the tangent space reaches $\tilde\bv$, whose distance from $\Mman(\Fm_\star)$ is $O(\mu^2)$, and the correction $-\Cm^{\dagger}\rv(\tilde\bv)$, orthogonal to the tangent space, returns it to a point $\bv^{(t+1)}$ that realizes $\Fm_\star$ to the tolerance $\tau$.}
\label{fig:iter}
\end{figure}

\subsection{Tangent Projection, Retraction, and the Overall Algorithm}
\label{sec:proj}
Fig.~\ref{fig:iter} depicts one iteration of the method: a projected gradient step along the tangent space, followed by a correction orthogonal to that space that brings the trial point back to within the feasibility tolerance. We now derive the two steps in turn.

A descent direction must be projected onto the tangent space so that the realized beamformer is unchanged to first order. The orthogonal projector onto $\Tsp_{\bv}=\ker(\Cm)$ is
\begin{equation}
\label{eq:proj}
\Pm_{\Tsp}=\Id-\Cm^{\dagger}\Cm=\Id-\Cm^{\TT}(\Cm\Cm^{\TT})^{\dagger}\Cm,
\end{equation}
where the first expression is the standard form of the orthogonal projector onto $\ker(\Cm)$ \cite{GolubVanLoan2013} and the second follows from the singular value decomposition of $\Cm$. When $\Cm$ has full row rank $2NK$, \eqref{eq:proj} reduces to $\Id-\Cm^{\TT}(\Cm\Cm^{\TT})^{-1}\Cm$. When $\rank(\Cm)<2NK$, the matrix $\Cm\Cm^{\TT}$ is singular and only the pseudoinverse form applies. An extreme case is a \emph{rigid} architecture, one with $d=0$ and $N_C<2NK$, whose tangent space contains only the zero vector and for which \eqref{eq:proj} returns $\Pm_{\Tsp}=\zerov$.

Let $\pvv\triangleq\Pm_{\Tsp}\nabla_{\bv}S$ be the projected gradient at $\bv^{(t)}$. For a small enough step size $\mu>0$, the step $\tilde\bv=\bv^{(t)}-\mu\pvv$ in Fig.~\ref{fig:iter} decreases $S$. However, $\tilde\bv$ does not in general satisfy $\Rmap(\tilde\bv)=\Fm_\star$. Since $\pvv\in\Tsp_{\bv^{(t)}}$, only the first-order term in \eqref{eq:DR} vanishes, so $\Rmap(\tilde\bv)-\Fm_\star=O(\mu^2)$. The correction derived next plays the role of a retraction \cite{AbsilBook2008}: it reduces this residual below the feasibility tolerance. Collect the realization residual $\Rmap(\tilde\bv)-\Fm_\star$ into a real vector $\rv(\tilde\bv)\in\mathbb{R}^{2NK}$ by stacking its real and imaginary parts, as in \eqref{eq:C}. We seek a correction $\Delta$ with $\Rmap(\tilde\bv+\Delta)=\Fm_\star$. Expanding $\Rmap$ at $\tilde\bv$ to first order as in \eqref{eq:DR}, with $\Cm=\Cm(\tilde\bv)$, replaces this condition with its first-order approximation $\rv(\tilde\bv)+\Cm\Delta=\zerov$, that is,
\begin{equation}
\label{eq:correq}
\Cm\Delta=-\rv(\tilde\bv),
\end{equation}
so any $\Delta$ solving it cancels the residual to first order. Whenever $N_C>2NK$, \eqref{eq:correq} has more unknowns than equations, so its solutions, when they exist, are not unique. We take the minimum-norm least-squares solution, which the pseudoinverse supplies \cite{GolubVanLoan2013} and which solves \eqref{eq:correq} exactly when $\Cm$ has full row rank,
\begin{equation}
\label{eq:retract}
\Delta=-\Cm^{\dagger}\rv(\tilde\bv).
\end{equation}
Two properties justify this choice of correction. First, it does not undo the descent. Its size is $\|\Delta\|\le\|\Cm^{\dagger}\|_2\|\rv(\tilde\bv)\|=O(\mu^2)$ at a fixed iterate, so it changes $S$ by $O(\mu^2)$ and leaves intact the $O(\mu)$ decrease obtained by the descent step. Being of minimum norm, it lies in the row space of $\Cm$, the orthogonal complement of $\ker(\Cm)$ \cite{GolubVanLoan2013}. It is therefore orthogonal to $\ker(\Cm(\tilde\bv))$, which approximates the tangent space for a small step, as drawn in Fig.~\ref{fig:iter}. Second, the correction converges quickly. Update \eqref{eq:retract} is a Gauss--Newton iteration on the feasibility condition. Under submersivity, $\Rmap$ is a submersion near $\tilde\bv$, so exact realizations exist within $O(\mu^2)$ of $\tilde\bv$. This is the zero-residual case with a full-row-rank Jacobian, in which this iteration converges locally quadratically \cite{Zeng2023Newton}. Starting from a residual that is already $O(\mu^2)$, one or two iterations bring it to the feasibility level reported in Section~\ref{sec:numerics}.

\begin{algorithm}[t]
\caption{Drift-tolerant realization}
\label{alg:main}
\begin{algorithmic}[1]
\State \textbf{Input:} feasible $\bv^{(0)}$ with $\Rmap(\bv^{(0)})=\Fm_\star$, initial step $\mu_0>0$, Armijo parameter $c_1\in(0,1)$, correction budget $n_{\mathrm{GN}}$, tolerances $\tau,\epsilon>0$.
\For{$t=0,1,2,\dots$}
  \State form $\Am=\Mm^{-1}$ at $\bv^{(t)}$, then $\nabla_{\bv}S$ by \eqref{eq:gradB}--\eqref{eq:gradb} and $\Cm=\Cm(\bv^{(t)})$ by \eqref{eq:C}
  \State project: $\pvv=\Pm_{\Tsp}\nabla_{\bv}S$ using \eqref{eq:proj}
  \State \textbf{if} $\|\pvv\|\le\epsilon$ \textbf{then stop}
  \State $\mu\leftarrow\mu_t$
  \Repeat
    \State $\tilde{\bv}\leftarrow\bv^{(t)}-\mu\pvv$
    \State apply \eqref{eq:retract} at $\tilde{\bv}$ at most $n_{\mathrm{GN}}$ times, stopping early once $\|\rv(\tilde{\bv})\|\le\tau$
    \State \textbf{if} $\|\rv(\tilde{\bv})\|>\tau$ \textbf{or} $S(\tilde{\bv})>S(\bv^{(t)})-c_1\mu\|\pvv\|^2$ \textbf{then} $\mu\leftarrow\mu/2$
  \Until{the trial is accepted or $\mu$ underflows}
  \State \textbf{if} $\mu$ underflowed \textbf{then stop}
  \State $\bv^{(t+1)}\leftarrow\tilde{\bv}$, \ $\mu_{t+1}\leftarrow\min\{2\mu,\mu_0\}$
\EndFor
\State \textbf{Output:} $\bv^{(t)}$ with $\Rmap(\bv^{(t)})=\Fm_\star$ to tolerance $\tau$.
\end{algorithmic}
\end{algorithm}

Algorithm~\ref{alg:main} assembles the two steps: step~4 keeps the descent direction in the tangent space, and step~9 reduces the second-order residual below $\tau$ when it succeeds. Step~10 is an Armijo backtracking test \cite{Armijo1966},~\cite{NocedalWright2006}. Starting from the step $\mu_t$, it halves the step until the trial lowers $S$ by at least a fixed fraction $c_1$ of the decrease predicted by the local slope. The same test also rejects any trial for which the correction failed to restore feasibility. Without this check, a large step that takes the Gauss--Newton correction out of its region of convergence could be accepted on the basis of an objective evaluated at a point that does not realize the target. When $d=0$, the projector is $\Pm_{\Tsp}=\zerov$ and the algorithm stops at step~5, since a rigid architecture has no redundancy to exploit.

\begin{remark}[Realizability and feasible initialization]
\label{rem:init}
Problem \eqref{eq:P} presumes that a feasible $\bv$ is available, and Algorithm~\ref{alg:main} starts from it. No construction of such a point is known for an arbitrary \ac{MiLAC} architecture. A necessary condition on every architecture is the spectral bound $\|\Fm_\star\|_2\le1$ of \eqref{eq:Fbound}. For the fully-connected architecture, the bound also guarantees that the target can be completed to a symmetric unitary scattering matrix \cite{Wu2026MiLAC}. A feasible point then follows in three steps. Complete the target in this way, invert \eqref{eq:cayley} for the susceptance matrix, and extract the components by \eqref{eq:entrywise}. The inversion requires $\Thetam+\Id$ to be nonsingular, which the completion of \cite{Wu2026MiLAC} does not guarantee in general. We use the construction only for targets where it holds, and check numerically that the result satisfies \eqref{eq:Rmap}. For sparser architectures, a construction is known only in special cases. On the stem-connected architecture, column-orthonormal targets admit the closed-form construction of \cite{Nerini2026Stem}, except in degenerate cases. For a general target, a surplus of components over the $2NK$ target conditions suggests that a realization exists, but a specific construction is beyond the scope of this paper. A realization on some component set extends to any superset with the added components at zero susceptance (Remark~\ref{rem:monotone}).
\end{remark}

\subsection{Convergence and Complexity}
\label{sec:complexity}

Provided every iteration ends with an accepted trial, Algorithm~\ref{alg:main} keeps every iterate within the feasibility tolerance $\tau$ and decreases the sensitivity monotonically. If, in addition, the accepted step sizes are bounded below by some $\mu_{\min}>0$, it drives the \emph{stationarity measure} $\|\Pm_{\Tsp}\nabla_{\bv}S\|$, the norm of the projected gradient, to zero. The smallest squared value of this measure over the first $T$ iterations then decays as $O(1/T)$, the rate standard for first-order methods on manifolds \cite{Boumal2019Rates}. Appendix~\ref{app:conv} proves these properties.

The cost of an iteration is dominated by a few dense linear-algebra operations, summarized in Table~\ref{tab:cost}. The inverse $\Am=\Mm^{-1}$ is formed once at cost $O(P^3)$ and shared by every component. By \eqref{eq:psirank1}, each $\Psim_c$ needs two matrix-vector products with $\Am$, so accumulating $\nabla_{\Bm}S$ over all components costs $O(N_CP^2)$. Evaluating the $N_C$ quadratic forms in \eqref{eq:gradb} costs $O(N_C)$, since each $\vvv_c$ has at most two nonzero entries. Given $\Am$, assembling the gradient is therefore quadratic in $P$ at a fixed component count, whereas the compact form \eqref{eq:compact} or a finite-difference gradient would cost $O(N_CP^3)$. Assembling $\Cm$ costs $O(N_CNK)$ given the $\wv_c$, which are already available. The projection \eqref{eq:proj} and the correction \eqref{eq:retract} then need a constant number of factorizations of $\Cm^{\TT}$, each at cost $O(N_C(2NK)^2)$. We factor $\Cm^{\TT}=\Qm\Rm$, which under submersivity gives $\Pm_{\Tsp}=\Id-\Qm\Qm^{\TT}$ and $\Cm^{\dagger}=\Qm\Rm^{-\TT}$. Forming the normal matrix $\Cm\Cm^{\TT}$ instead would cost the same order but square the condition number of $\Cm$. The per-iteration total is
\begin{equation}
\label{eq:cost}
O\big(P^3+N_CP^2+N_C(2NK)^2+(2NK)^3\big).
\end{equation}

\begin{table}[t]
\centering
\caption{Per-iteration cost of Algorithm~\ref{alg:main}.}
\label{tab:cost}
\small
\begin{tabular}{@{}lc@{}}
\toprule
Step & Cost \\
\midrule
Inverse $\Am=\Mm^{-1}$ & $O(P^3)$ \\
Gradient $\nabla_{\bv}S$ by \eqref{eq:psirank1} & $O(N_CP^2)$ \\
Jacobian, projection, correction & $O(N_C(2NK)^2{+}(2NK)^3)$ \\
\bottomrule
\end{tabular}
\end{table}

\section{Extension to Correlated Drift}
\label{sec:analysis}

Algorithm~\ref{alg:main} was developed for the i.i.d. objective $S(\bv)$. Only its gradient depends on that choice, since the manifold, tangent space, projection, and correction depend on $\Rmap(\bv)=\Fm_\star$ alone. In this section, we model correlated drift, extend the closed-form gradient to an arbitrary covariance matrix, and show that a shift shared by the port-to-ground components leaves an error that no realization removes.

\subsection{Drift-Correlation Models}
\label{sec:covmodels}

Correlation between component drifts has a physical origin. In electronically tunable surfaces, phase errors are reported at two scales \cite{Yang2023PhaseErr}. Device-level causes, such as quantization of the control setting and fabrication tolerance, perturb each element on its own. Group-level causes, such as carrier-frequency mismatch, populations of failed control diodes, and panel deformation, act on whole groups at once. The resulting errors are sorted in \cite{Yang2023PhaseErr} into globally i.i.d., grouped i.i.d., and grouped fixed categories. A \ac{MiLAC} admits the same two scales. Each component drifts independently through its own device tolerance. Components tied to one shared driver, such as a bias line, a thermal zone, or a supply rail, additionally receive a shift in common. The drift vector then decomposes as
\begin{equation}
\label{eq:decomp}
\gv=\gv_0+\sum_{l}\xi_l\mathbf{1}_{\Cset_l},
\end{equation}
where $\gv_0$ collects the independent device-tolerance drifts, with $\mathbb{E}\{\gv_0\gv_0^{\TT}\}=\beta\Id$. The group $\Cset_l\subseteq\Cset$ collects the components tied to the $l$-th driver, and $\xi_l$ is that driver's zero-mean shared shift, with variance $\alpha_l$ and uncorrelated with $\gv_0$ and with the other drivers. The indicator $\mathbf{1}_{\Cset_l}\in\{0,1\}^{N_C}$ has $c$-th entry $1$ if $c\in \Cset_l$ and $0$ otherwise. The groups $\Cset_l$ are taken pairwise disjoint. Taking covariances in \eqref{eq:decomp} gives the grouped covariance model
\begin{equation}
\label{eq:grouped}
\Sigmam_g=\beta\Id+\sum_{l}\alpha_l\mathbf{1}_{\Cset_l}\mathbf{1}_{\Cset_l}^{\TT},
\qquad \beta,\alpha_l\ge0.
\end{equation}
The shared part is rank one on each group, since the single scalar $\xi_l$ enters $\gv$ as $\xi_l\mathbf{1}_{\Cset_l}$. Entrywise, $\Sigmam_g$ has $\beta$ on the diagonal outside every group and $\beta+\alpha_l$ inside group $l$, $\alpha_l$ between two distinct components of group $l$, and zero elsewhere. Equation \eqref{eq:grouped} thus captures both scales, with an independent per-device part and a fully correlated within-group part. Taking a single group containing every component and normalizing the per-component variance to one, that is, $\beta=1-\alpha$ and a single shared shift of variance $\alpha$, reduces \eqref{eq:grouped} to the \emph{common-mode} model
\begin{equation}
\label{eq:cm}
\Sigmam_g=(1-\alpha)\Id+\alpha\mathbf{1}\mathbf{1}^{\TT},
\qquad \alpha\in[0,1],
\end{equation}
in which every pair of components has correlation $\alpha$, so $\alpha$ interpolates from i.i.d. drift to one fully shared driver.

\subsection{Algorithm under Correlated Drift}
\label{sec:corr}
Proposition~\ref{prop:corrgrad} gives the gradient of the correlated objective in the outer-product form of Proposition~\ref{prop:grad}.

\begin{proposition}[Correlated-drift gradient]
\label{prop:corrgrad}
Let the covariance matrix $\Sigmam_g$ be real symmetric positive semidefinite, let $S_{\Sigmam}(\bv)\triangleq\Tr(\Sigmam_g\Gm)$ be the correlated objective of \eqref{eq:general}, and define the covariance-weighted aggregates
\begin{equation}
\label{eq:Wbar}
\overline{\Wm}_c\triangleq\sum_{a\in\Cset}[\Sigmam_g]_{a,c}\,\widehat{\wv}_{a,\Oset}\widehat{\wv}_{a,\Iset}^{\TT},
\qquad c\in\Cset,
\end{equation}
with $\widehat{\wv}$ as in Proposition~\ref{prop:grad}. Then $S_{\Sigmam}(\bv)$ is differentiable and
\begin{equation}
\label{eq:gradcorr}
\nabla_{\Bm}S_{\Sigmam}=8Y_0^2\sum_{c\in\Cset}\Imag\{\overline{\Psim}_c\},
\end{equation}
where each $\overline{\Psim}_c$ is again the sum of two outer products,
\begin{equation}
\label{eq:corrrank1}
\overline{\Psim}_c=\wv_c\big(\Am\overline{\Wm}_c^{*}\wv_c\big)^{\TT}
+\big(\Am\overline{\Wm}_c^{\HH}\wv_c\big)\wv_c^{\TT},
\end{equation}
and the component gradient follows as in \eqref{eq:gradb}.
\end{proposition}

\begin{IEEEproof}
See Appendix~\ref{app:grad}.
\end{IEEEproof}

Relative to Proposition~\ref{prop:grad}, only the aggregates $\overline{\Wm}_c$ are new. Each $\overline{\Wm}_c$ sums the matrices $\Wm_a$ of Proposition~\ref{prop:grad} over all components $a$, weighted by the drift covariance between components $a$ and $c$, and it reduces to $\Wm_c$ when $\Sigmam_g=\Id$. For a dense $\Sigmam_g$, their assembly is dominated by response inner products across component pairs, at cost $O(N_C^2(N{+}K)+N_CP^2)$ against the $O(N_CP^2)$ of Table~\ref{tab:cost}. The models of Section~\ref{sec:covmodels} are cheaper: \eqref{eq:grouped} requires one aggregate per group, and \eqref{eq:cm} a single aggregate, which restores the cost order of the i.i.d. case. The guarantees of Section~\ref{sec:complexity} also carry over, since $S_{\Sigmam}$ is smooth in $\bv$ and nonnegative.

\begin{remark}[Optimizing without knowing the covariance]
\label{rem:certificate}
Minimizing the i.i.d. objective $S(\bv)$ also minimizes an upper bound on the mean squared beamformer error under \emph{any} correlated drift. For every covariance matrix $\Sigmam_g$,
\begin{equation}
\label{eq:cert}
\Tr(\Sigmam_g\Gm)\le\lambda_{\max}(\Sigmam_g)\,S(\bv)
\end{equation}
because $\Sigmam_g\preceq\lambda_{\max}(\Sigmam_g)\Id$ gives $\Tr(\Sigmam_g\Gm)\le\lambda_{\max}(\Sigmam_g)\Tr(\Gm)$ for positive semidefinite $\Gm$ \cite{HornJohnson2013}, together with $\Tr(\Gm)=S(\bv)$. The factor $\lambda_{\max}(\Sigmam_g)$ does not depend on the realization, so the bound is minimized without knowing $\Sigmam_g$. In practice, $\Sigmam_g$ is rarely known, since estimating it requires measuring the correlation between every pair of tunable components.
\end{remark}

\subsection{A Fundamental Limit under Common-Mode Drift}
\label{sec:floor}
Within the models of Section~\ref{sec:covmodels}, re-tuning reduces the error caused by the independent part $\gv_0$. It cannot remove the error caused by a shift shared by all port-to-ground components, which obeys a lower bound depending on $\Fm_\star$ alone. This is the instance of \eqref{eq:decomp} with a single group, the set of port-to-ground components, whose shared shift we write $\xi$. On an architecture carrying a port-to-ground component at every port, the port-to-ground outer products $\Gammam_c=\ev_k\ev_k^{\TT}$ sum to the identity, so the perturbation is $\delta\Bm=\xi\Id$.

\begin{proposition}[Common-mode floor]
\label{prop:floor}
Let $\delta\Bm=\xi\Id$ for a real scalar $\xi$, which is the drift produced when every port-to-ground component shifts by $\xi$ and the inter-port components do not. Then for every $\bv\in\Mman(\Fm_\star)$,
\begin{equation}
\label{eq:floor}
\|\delta\Fm\|_F\ \ge\ \frac{|\xi|}{2Y_0}\,\|\Fm_\star\|_F\Big(1-\sqrt{1-\sigma_{\min}^2(\Fm_\star)}\Big).
\end{equation}
The right side does not depend on the realization and is strictly positive if and only if $\Fm_\star$ has full column rank $K$.
\end{proposition}

\begin{IEEEproof}
See Appendix~\ref{app:floor}.
\end{IEEEproof}

In beamforming, the columns of $\Fm_\star$ are the per-stream beamformers, which a design serving $K$ distinct streams keeps linearly independent, so the bound is strictly positive.

\begin{remark}[Scope of the floor]
\label{rem:floorscope}
Proposition~\ref{prop:floor} is stated for the ground-only common mode because that case admits the closed-form bound \eqref{eq:floor}. Consider instead a driver spanning all components, which is the common-mode model \eqref{eq:cm} with shared shift $\xi$. Then $\delta\Bm=\xi\sum_{c\in\Cset}\Gammam_c$, and the error is $\xi\Dm$ with $\Dm\triangleq\sum_{c\in\Cset}\Jm_c$. In the runs of Section~\ref{sec:res-corr}, the minimization of $\|\Dm\|_F^2$ over $\Mman(\Fm_\star)$ stops at a strictly positive value. This is a numerical observation only, since the proof of \eqref{eq:floor} does not extend to a general $\sum_c\Gammam_c$.
\end{remark}

\section{Numerical Results}
\label{sec:numerics}
\subsection{Setup}
\label{sec:setup}
In this section, we evaluate Algorithm~\ref{alg:main} and compare \ac{MiLAC} architectures ranging from the stem-connected one to the fully-connected one, in terms of drift sensitivity and beampattern. Unless otherwise specified, we take $N=64$ antennas and $K=4$ data streams, so $P=68$ ports and $2NK=512$ real target conditions, and we normalize $Y_0=1$. The target is a regularized zero-forcing multiuser beamformer
\begin{equation}
\Fm_\star\propto\Hm^{\HH}(\Hm\Hm^{\HH}+\tfrac{K}{\rho}\Id_K)^{-1},
\end{equation}
where $\Hm\in\mathbb{C}^{K\times N}$ collects the user channels and $\rho=10$, that is $10$~dB, is the signal-to-noise ratio setting the regularization. Each user channel is Rician with a $10$~dB ratio between its line-of-sight and non-line-of-sight powers. The line-of-sight component is the normalized steering vector $[\av(\theta)]_n=e^{j\pi(n-1)\sin\theta}/\sqrt{N}$ of the half-wavelength uniform linear array, and the four users lie at $-41.0^\circ$, $-9.0^\circ$, $20.1^\circ$, and $48.6^\circ$. The target is scaled so that $\|\Fm_\star\|_F=1$, which places it inside the spectral bound \eqref{eq:Fbound}. By \eqref{eq:Fdef} the physically realized beamformer is $\Fmil=\Fm_\star/2$, so this corresponds to a transmit power of $\|\Fmil\|_F^2=1/4$ for unit-power data symbols.

 \begin{figure}[t]
\centering
\subfloat[]{%
\begin{tikzpicture}
\begin{axis}[
    width=0.96\linewidth, height=3.3cm,
    ylabel={$S(\bv^{(t)})$},
    xmode=log, xmin=1, xmax=1500, ymin=0, ymax=720,
    grid=both, grid style={black!12},
    tick label style={font=\scriptsize}, label style={font=\small},
    every axis plot/.append style={line width=0.8pt}
]
\addplot[blue, no marks] table[x=iter, y=S, skip coords between index={0}{1}] {data/conv.dat};
\end{axis}
\end{tikzpicture}%
\label{fig:conv-obj}}
\\[-4pt]
\subfloat[]{%
\begin{tikzpicture}
\begin{axis}[
    width=0.96\linewidth, height=3.3cm,
    xlabel={Iteration $t$}, ylabel={$\|\Pm_{\Tsp}\nabla_{\bv}S\|$},
    xmode=log, xmin=1, xmax=1500, ymode=log, ymin=4e-3, ymax=200,
    grid=both, grid style={black!12},
    tick label style={font=\scriptsize}, label style={font=\small},
    every axis plot/.append style={line width=0.8pt}
]
\addplot[blue, no marks] table[x=iter, y=gnorm, skip coords between index={0}{1}] {data/conv_grad.dat};
\end{axis}
\end{tikzpicture}%
\label{fig:conv-stat}}
\caption{Convergence of Algorithm~\ref{alg:main} on the fully-connected \acs{MiLAC}, when $N=64$ and $K=4$, so that $N_C=2346$ and $d=1834$: (a) drift sensitivity $S(\bv^{(t)})$, (b) stationarity measure $\|\Pm_{\Tsp}\nabla_{\bv}S\|$.}
\label{fig:conv}
\end{figure}
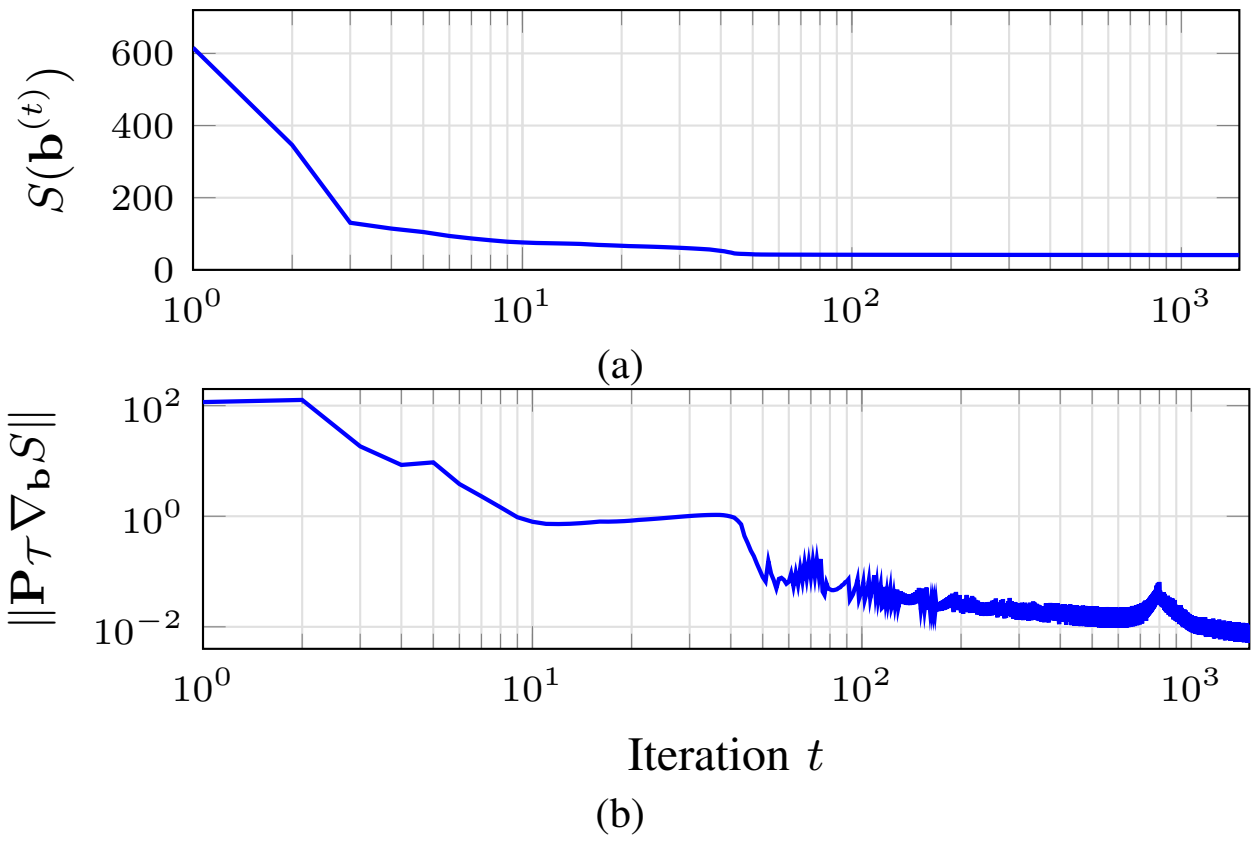

Comparing architectures requires a realization of $\Fm_\star$ on each of them. Setting the components that a sparser architecture lacks to zero changes $\Bm$, so the fully-connected realization would no longer produce $\Fm_\star$, and a realization on the sparser architecture itself is known only for column-orthonormal targets \cite{Nerini2026Stem,Zhang2026SCMiLAC}, which $\Fm_\star$ is not. We therefore compare all architectures on one network. We construct a single realization of $\Fm_\star$ on the fully-connected architecture, in closed form by Remark~\ref{rem:init}, and use it as the nominal realization $\bv_{\mathrm{nom}}$ of every architecture. A sparser architecture re-tunes only its own components, which we call the \emph{re-tunable} components, while the other components keep their values in $\bv_{\mathrm{nom}}$ and are taken to be free of drift. The target, $\bv_{\mathrm{nom}}$, and the network are then the same for every architecture. Only the re-tunable set changes, and it fixes both the admittance redundancy and the set of components that drift. We use this scheme only for the comparison and do not propose it as an implementation, since a sparser architecture is meant to reduce the number of components.

Formally, with $\Aset\subseteq\Cset$ the re-tunable set, the susceptance matrix splits as $\Bm=\Bm_{\mathrm{fix}}+\sum_{c\in\Aset}b_c\Gammam_c$ with $\Bm_{\mathrm{fix}}=\sum_{c\notin\Aset}[\bv_{\mathrm{nom}}]_c\Gammam_c$ held fixed, and everything from \eqref{eq:S} onwards applies with the sums over $\Cset$ replaced by sums over $\Aset$.

We report the nominal sensitivity $S(\bv_{\mathrm{nom}})$, the sensitivity $S(\bv^\star)$ that Algorithm~\ref{alg:main} attains from $\bv_{\mathrm{nom}}$, and the robustness gain $\gamma\triangleq S(\bv_{\mathrm{nom}})/S(\bv^\star)\ge1$, which equals one whenever $d=0$. Algorithm~\ref{alg:main} runs with $c_1=10^{-4}$, $\tau=10^{-11}$, $\epsilon=10^{-7}$, $\mu_0=10^{4}$, and $n_{\mathrm{GN}}=8$ throughout, and we stop a run after $1500$ iterations. A run ends at step~5 when the stationarity measure falls below $\epsilon$, at step~12 when the step size underflows, or when that cap is reached.

\subsection{Convergence and Sensitivity Reduction}
\label{sec:res-conv}
\looseness=-1 We first check that Algorithm~\ref{alg:main} lowers the drift sensitivity while holding the beamformer at the target. In Fig.~\ref{fig:conv}, we report the convergence of Algorithm~\ref{alg:main} on the fully-connected \ac{MiLAC}, where $N=64$, $K=4$, $N_C=2346$, and $d=1834$. As shown in Fig.~\ref{fig:conv-obj}, the drift sensitivity falls from $S(\bv_{\mathrm{nom}})=673.7$ to $S(\bv^\star)=41.04$, a reduction of $16.4\times$. This reduction requires no additional component, and the realized beamformer stays at the target to the tolerance $\tau=10^{-11}$ throughout. Most of the decrease occurs within the first hundred iterations. As shown in Fig.~\ref{fig:conv-stat}, the stationarity measure $\|\Pm_{\Tsp}\nabla_{\bv}S(\bv)\|$ peaks early and then falls by more than four orders of magnitude. This is the decrease toward zero predicted in Section~\ref{sec:complexity} under its lower bound on the accepted step sizes.

\subsection{Gradient Cost}
\label{sec:res-cost}
Each iteration of Algorithm~\ref{alg:main} assembles the gradient of Proposition~\ref{prop:grad}, so we next compare the cost of its two forms. In Table~\ref{tab:grad}, we report the time of one full gradient assembly on fully-connected \acp{MiLAC} with $K=4$ and a growing number of antennas, comparing the compact form \eqref{eq:compact} with the outer-product form \eqref{eq:psirank1}. Both forms return the same $\Psim_c$ by Proposition~\ref{prop:grad}, so only their computation times differ. Timings are measured on a machine with an M5 processor and $32$~GB of memory, each entry the median over repetitions with the two forms timed back to back. As shown in the table, the outer-product form is faster at every $P$ tested, and its speedup grows with $P$, from $2.3\times$ at $P=24$ to $23.4\times$ at $P=96$, since by Section~\ref{sec:complexity} the compact form costs an extra factor of $P$ per component.

\begin{table}[t]
\centering
\caption{Time of one gradient assembly by the compact form \eqref{eq:compact} and the outer-product form \eqref{eq:psirank1}.}
\label{tab:grad}
\begin{tabular}{@{}ccccc@{}}
\toprule
$P$ & $N_C$ & Form \eqref{eq:compact} [ms] & Form \eqref{eq:psirank1} [ms] & Speedup \\
\midrule
$24$ & $300$  & $6.70$    & $2.91$   & $2.3\times$ \\
$36$ & $666$  & $38.30$   & $8.52$   & $4.5\times$ \\
$48$ & $1176$ & $207.31$  & $19.12$  & $10.8\times$ \\
$68$ & $2346$ & $762.12$  & $59.68$  & $12.8\times$ \\
$96$ & $4656$ & $4574.70$ & $195.85$ & $23.4\times$ \\
\bottomrule
\end{tabular}
\end{table}

\begin{figure}[t]
\centering
\subfloat[]{%
\begin{tikzpicture}
\begin{axis}[
    width=0.96\linewidth, height=2.9cm,
    ylabel={$S(\bv_{\mathrm{nom}})$},
    xmode=log, xmin=3, xmax=3000, ymin=550, ymax=690, ytick={560,620,680},
    grid=both, grid style={black!12},
    tick label style={font=\scriptsize}, label style={font=\small},
    every axis plot/.append style={line width=0.8pt, mark size=1.8pt}
]
\addplot[black!55, mark=square*, densely dashed] table[x=d, y=Snom] {data/sweep.dat};
\end{axis}
\end{tikzpicture}%
\label{fig:sweep-sens}}
\\[-4pt]
\subfloat[]{%
\begin{tikzpicture}
\begin{axis}[
    width=0.96\linewidth, height=2.9cm,
    ylabel={$S(\bv^\star)$},
    xmode=log, xmin=3, xmax=3000, ymin=0, ymax=180, ytick={0,60,120,180},
    grid=both, grid style={black!12},
    tick label style={font=\scriptsize}, label style={font=\small},
    every axis plot/.append style={line width=0.8pt, mark size=1.8pt}
]
\addplot[blue, mark=*] table[x=d, y=Sstar] {data/sweep.dat};
\end{axis}
\end{tikzpicture}%
\label{fig:sweep-star}}
\\[-4pt]
\subfloat[]{%
\begin{tikzpicture}
\begin{axis}[
    width=0.96\linewidth, height=3.0cm,
    xlabel={Admittance redundancy $d$}, ylabel={Robustness gain $\gamma$},
    xmode=log, xmin=3, xmax=3000, ymin=0,
    grid=both, grid style={black!12},
    tick label style={font=\scriptsize}, label style={font=\small},
    every axis plot/.append style={line width=0.8pt, mark size=1.8pt}
]
\addplot[blue, mark=*] table[x=d, y=gain] {data/sweep.dat};
\end{axis}
\end{tikzpicture}%
\label{fig:sweep-gain}}
\caption{Architectures along the nested chain of Section~\ref{sec:res-sweep}, from the stem-connected to the fully-connected \acs{MiLAC}, when $N=64$ and $K=4$: (a) nominal sensitivity $S(\bv_{\mathrm{nom}})$, (b) attained sensitivity $S(\bv^\star)$, (c) robustness gain $\gamma$. Each point is one complete run of Algorithm~\ref{alg:main}.}
\label{fig:sweep}
\end{figure}
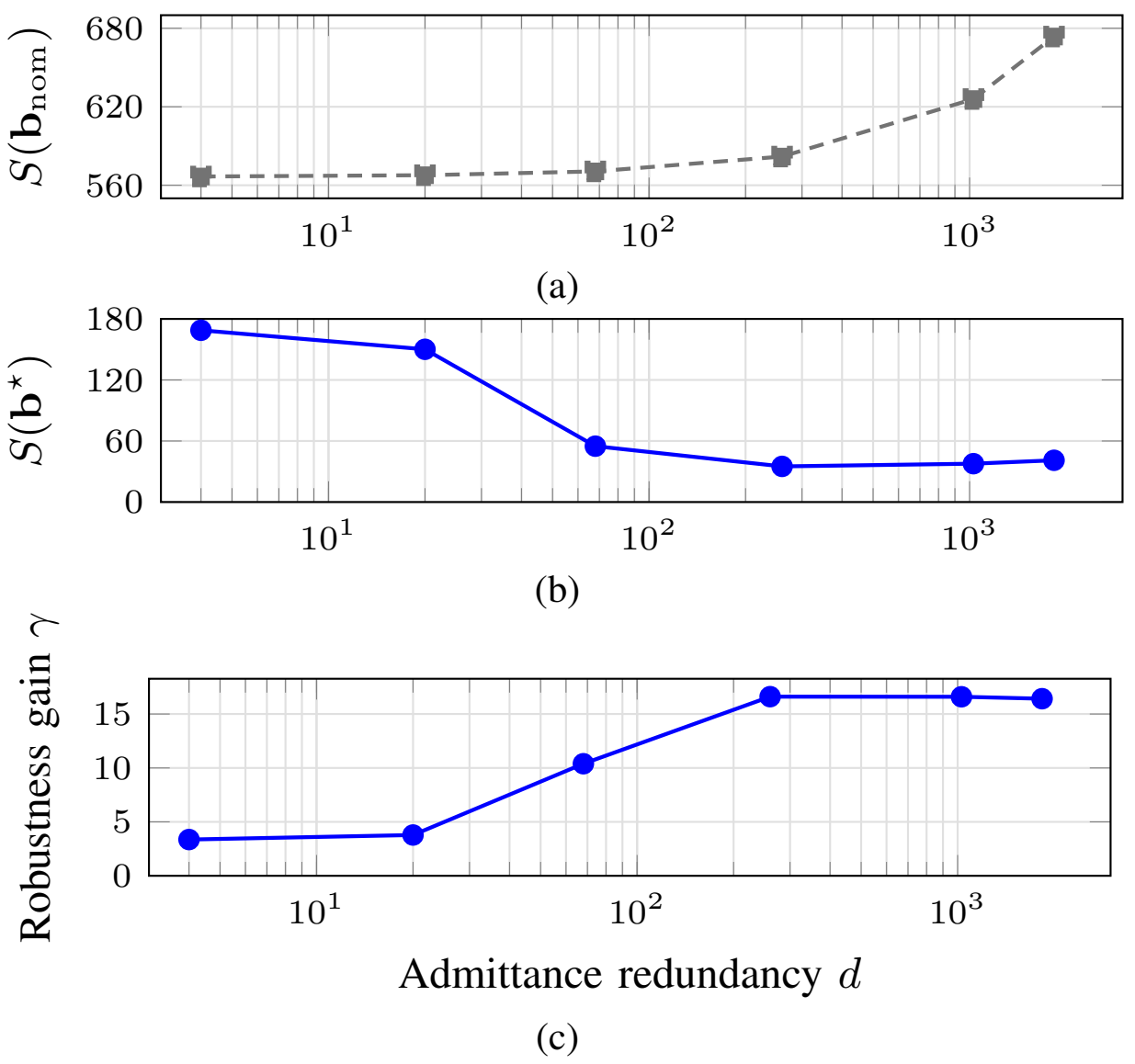

\subsection{Redundancy Sweep}
\label{sec:res-sweep}
We now ask how the attainable sensitivity depends on the admittance redundancy. In Fig.~\ref{fig:sweep}, we compare architectures along a nested chain running from the stem-connected \ac{MiLAC} to the fully-connected one. The stem-connected architecture, whose $Q=2K-1=7$ central ports connect to all others \cite{Nerini2026Stem,Zhang2026SCMiLAC}, omits the $\binom{N-K+1}{2}=1830$ inter-port components among the non-central antenna ports. We order the components with those of the stem-connected architecture first and the remaining $1830$ afterwards, in one randomly drawn order that is held fixed throughout. Each chain member re-tunes a prefix of that order and holds the remaining components fixed, following the scheme of Section~\ref{sec:setup}. We evaluate six members, with $516$, $532$, $580$, $772$, $1540$, and $2346$ re-tunable components. On every member the Jacobian attains full row rank $2NK=512$. The admittance redundancy $d$ therefore equals $N_C-2NK$, growing from $4$ at the stem-connected member to $1834$ at the fully-connected one.

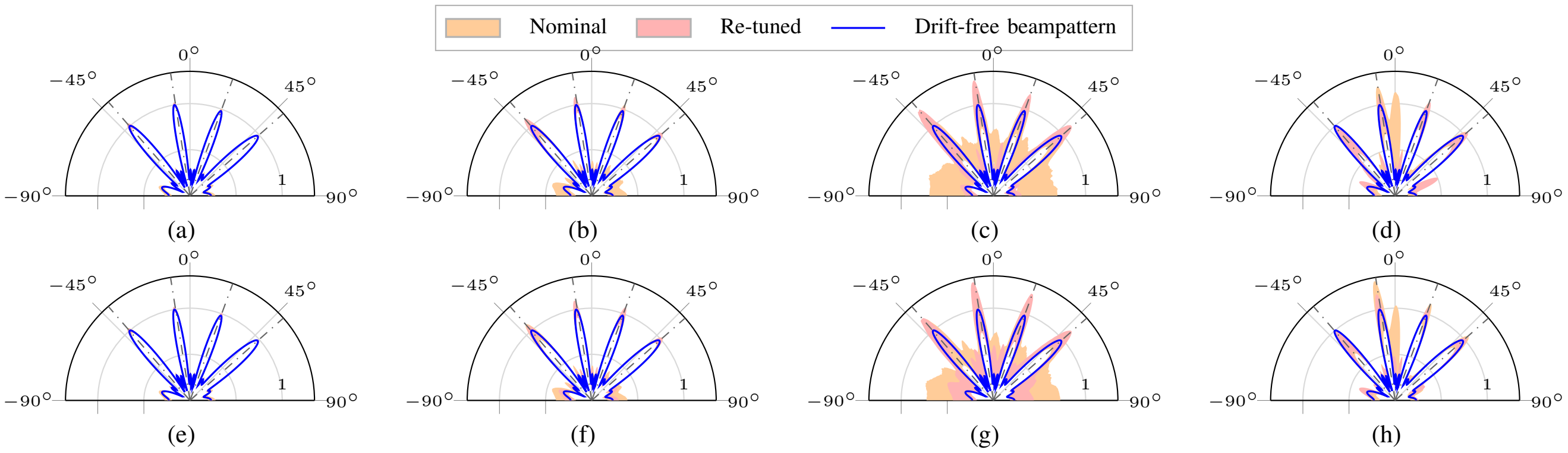
\begin{figure*}[t]
\centering
 \pgfplotslegendfromname{beamlegend}\\[-1.1ex]
\subfloat[]{%
\begin{tikzpicture}
\begin{polaraxis}[
    width=0.24\textwidth, height=0.24\textwidth,
    xmin=0, xmax=180, ymin=0, ymax=1.35,
    xtick={0,45,90,135,180},
    xticklabels={$90^\circ$,$45^\circ$,$0^\circ$,$-45^\circ$,$-90^\circ$},
    ytick={0.5,1}, yticklabels={,$1$},
    grid=both, grid style={black!15},
    tick label style={font=\tiny},
    legend style={font=\scriptsize, draw=black!30, legend columns=3, column sep=0.25cm},
    legend to name=beamlegend,
    legend cell align={left},
    every axis plot/.append style={line width=0.6pt}
]
\addlegendimage{area legend, fill=orange!40, draw=none}
\addlegendentry{Nominal}
\addlegendimage{area legend, fill=red!30, draw=none}
\addlegendentry{Re-tuned}
\addlegendimage{blue, line width=0.6pt}
\addlegendentry{Drift-free beampattern}
\addplot[draw=none, fill=orange!40, forget plot, x filter/.expression={90-x}] table[x=theta, y=r] {data/beam_band_nom_s1.dat} -- cycle;
\addplot[draw=none, fill=red!30, forget plot, x filter/.expression={90-x}] table[x=theta, y=r] {data/beam_band_opt_s1.dat} -- cycle;
\addplot[blue, forget plot, x filter/.expression={90-x}] table[x=theta, y=target] {data/beam.dat};
\draw[black!60, dashdotted, line width=0.4pt] (axis cs:131.0,0) -- (axis cs:131.0,1.35);
\draw[black!60, dashdotted, line width=0.4pt] (axis cs:99.0,0) -- (axis cs:99.0,1.35);
\draw[black!60, dashdotted, line width=0.4pt] (axis cs:69.9,0) -- (axis cs:69.9,1.35);
\draw[black!60, dashdotted, line width=0.4pt] (axis cs:41.4,0) -- (axis cs:41.4,1.35);
\end{polaraxis}
\end{tikzpicture}%
\label{fig:beam-a}}
\hfil
\subfloat[]{%
\begin{tikzpicture}
\begin{polaraxis}[
    width=0.24\textwidth, height=0.24\textwidth,
    xmin=0, xmax=180, ymin=0, ymax=1.35,
    xtick={0,45,90,135,180},
    xticklabels={$90^\circ$,$45^\circ$,$0^\circ$,$-45^\circ$,$-90^\circ$},
    ytick={0.5,1}, yticklabels={,$1$},
    grid=both, grid style={black!15},
    tick label style={font=\tiny},
    every axis plot/.append style={line width=0.6pt}
]
\addplot[draw=none, fill=orange!40, forget plot, x filter/.expression={90-x}] table[x=theta, y=r] {data/beam_band_nom_s2.dat} -- cycle;
\addplot[draw=none, fill=red!30, forget plot, x filter/.expression={90-x}] table[x=theta, y=r] {data/beam_band_opt_s2.dat} -- cycle;
\addplot[blue, forget plot, x filter/.expression={90-x}] table[x=theta, y=target] {data/beam.dat};
\draw[black!60, dashdotted, line width=0.4pt] (axis cs:131.0,0) -- (axis cs:131.0,1.35);
\draw[black!60, dashdotted, line width=0.4pt] (axis cs:99.0,0) -- (axis cs:99.0,1.35);
\draw[black!60, dashdotted, line width=0.4pt] (axis cs:69.9,0) -- (axis cs:69.9,1.35);
\draw[black!60, dashdotted, line width=0.4pt] (axis cs:41.4,0) -- (axis cs:41.4,1.35);
\end{polaraxis}
\end{tikzpicture}%
\label{fig:beam-b}}
\hfil
\subfloat[]{%
\begin{tikzpicture}
\begin{polaraxis}[
    width=0.24\textwidth, height=0.24\textwidth,
    xmin=0, xmax=180, ymin=0, ymax=1.35,
    xtick={0,45,90,135,180},
    xticklabels={$90^\circ$,$45^\circ$,$0^\circ$,$-45^\circ$,$-90^\circ$},
    ytick={0.5,1}, yticklabels={,$1$},
    grid=both, grid style={black!15},
    tick label style={font=\tiny},
    every axis plot/.append style={line width=0.6pt}
]
\addplot[draw=none, fill=orange!40, forget plot, x filter/.expression={90-x}] table[x=theta, y=r] {data/beam_band_nom_s3.dat} -- cycle;
\addplot[draw=none, fill=red!30, forget plot, x filter/.expression={90-x}] table[x=theta, y=r] {data/beam_band_opt_s3.dat} -- cycle;
\addplot[blue, forget plot, x filter/.expression={90-x}] table[x=theta, y=target] {data/beam.dat};
\draw[black!60, dashdotted, line width=0.4pt] (axis cs:131.0,0) -- (axis cs:131.0,1.35);
\draw[black!60, dashdotted, line width=0.4pt] (axis cs:99.0,0) -- (axis cs:99.0,1.35);
\draw[black!60, dashdotted, line width=0.4pt] (axis cs:69.9,0) -- (axis cs:69.9,1.35);
\draw[black!60, dashdotted, line width=0.4pt] (axis cs:41.4,0) -- (axis cs:41.4,1.35);
\end{polaraxis}
\end{tikzpicture}%
\label{fig:beam-c}}
\hfil
\subfloat[]{%
\begin{tikzpicture}
\begin{polaraxis}[
    width=0.24\textwidth, height=0.24\textwidth,
    xmin=0, xmax=180, ymin=0, ymax=1.35,
    xtick={0,45,90,135,180},
    xticklabels={$90^\circ$,$45^\circ$,$0^\circ$,$-45^\circ$,$-90^\circ$},
    ytick={0.5,1}, yticklabels={,$1$},
    grid=both, grid style={black!15},
    tick label style={font=\tiny},
    every axis plot/.append style={line width=0.6pt}
]
\addplot[draw=none, fill=orange!40, forget plot, x filter/.expression={90-x}] table[x=theta, y=r] {data/beam_band_nom_cm.dat} -- cycle;
\addplot[draw=none, fill=red!30, forget plot, x filter/.expression={90-x}] table[x=theta, y=r] {data/beam_band_opt_cm.dat} -- cycle;
\addplot[blue, forget plot, x filter/.expression={90-x}] table[x=theta, y=target] {data/beam.dat};
\draw[black!60, dashdotted, line width=0.4pt] (axis cs:131.0,0) -- (axis cs:131.0,1.35);
\draw[black!60, dashdotted, line width=0.4pt] (axis cs:99.0,0) -- (axis cs:99.0,1.35);
\draw[black!60, dashdotted, line width=0.4pt] (axis cs:69.9,0) -- (axis cs:69.9,1.35);
\draw[black!60, dashdotted, line width=0.4pt] (axis cs:41.4,0) -- (axis cs:41.4,1.35);
\end{polaraxis}
\end{tikzpicture}%
\label{fig:beam-d}}
\\[-2pt]
\subfloat[]{%
\begin{tikzpicture}
\begin{polaraxis}[
    width=0.24\textwidth, height=0.24\textwidth,
    xmin=0, xmax=180, ymin=0, ymax=1.35,
    xtick={0,45,90,135,180},
    xticklabels={$90^\circ$,$45^\circ$,$0^\circ$,$-45^\circ$,$-90^\circ$},
    ytick={0.5,1}, yticklabels={,$1$},
    grid=both, grid style={black!15},
    tick label style={font=\tiny},
    every axis plot/.append style={line width=0.6pt}
]
\addplot[draw=none, fill=orange!40, forget plot, x filter/.expression={90-x}] table[x=theta, y=r] {data/beam_band_nom_s1_sc.dat} -- cycle;
\addplot[draw=none, fill=red!30, forget plot, x filter/.expression={90-x}] table[x=theta, y=r] {data/beam_band_opt_s1_sc.dat} -- cycle;
\addplot[blue, forget plot, x filter/.expression={90-x}] table[x=theta, y=target] {data/beam.dat};
\draw[black!60, dashdotted, line width=0.4pt] (axis cs:131.0,0) -- (axis cs:131.0,1.35);
\draw[black!60, dashdotted, line width=0.4pt] (axis cs:99.0,0) -- (axis cs:99.0,1.35);
\draw[black!60, dashdotted, line width=0.4pt] (axis cs:69.9,0) -- (axis cs:69.9,1.35);
\draw[black!60, dashdotted, line width=0.4pt] (axis cs:41.4,0) -- (axis cs:41.4,1.35);
\end{polaraxis}
\end{tikzpicture}%
\label{fig:beam-e}}
\hfil
\subfloat[]{%
\begin{tikzpicture}
\begin{polaraxis}[
    width=0.24\textwidth, height=0.24\textwidth,
    xmin=0, xmax=180, ymin=0, ymax=1.35,
    xtick={0,45,90,135,180},
    xticklabels={$90^\circ$,$45^\circ$,$0^\circ$,$-45^\circ$,$-90^\circ$},
    ytick={0.5,1}, yticklabels={,$1$},
    grid=both, grid style={black!15},
    tick label style={font=\tiny},
    every axis plot/.append style={line width=0.6pt}
]
\addplot[draw=none, fill=orange!40, forget plot, x filter/.expression={90-x}] table[x=theta, y=r] {data/beam_band_nom_s2_sc.dat} -- cycle;
\addplot[draw=none, fill=red!30, forget plot, x filter/.expression={90-x}] table[x=theta, y=r] {data/beam_band_opt_s2_sc.dat} -- cycle;
\addplot[blue, forget plot, x filter/.expression={90-x}] table[x=theta, y=target] {data/beam.dat};
\draw[black!60, dashdotted, line width=0.4pt] (axis cs:131.0,0) -- (axis cs:131.0,1.35);
\draw[black!60, dashdotted, line width=0.4pt] (axis cs:99.0,0) -- (axis cs:99.0,1.35);
\draw[black!60, dashdotted, line width=0.4pt] (axis cs:69.9,0) -- (axis cs:69.9,1.35);
\draw[black!60, dashdotted, line width=0.4pt] (axis cs:41.4,0) -- (axis cs:41.4,1.35);
\end{polaraxis}
\end{tikzpicture}%
\label{fig:beam-f}}
\hfil
\subfloat[]{%
\begin{tikzpicture}
\begin{polaraxis}[
    width=0.24\textwidth, height=0.24\textwidth,
    xmin=0, xmax=180, ymin=0, ymax=1.35,
    xtick={0,45,90,135,180},
    xticklabels={$90^\circ$,$45^\circ$,$0^\circ$,$-45^\circ$,$-90^\circ$},
    ytick={0.5,1}, yticklabels={,$1$},
    grid=both, grid style={black!15},
    tick label style={font=\tiny},
    every axis plot/.append style={line width=0.6pt}
]
\addplot[draw=none, fill=orange!40, forget plot, x filter/.expression={90-x}] table[x=theta, y=r] {data/beam_band_nom_s3_sc.dat} -- cycle;
\addplot[draw=none, fill=red!30, forget plot, x filter/.expression={90-x}] table[x=theta, y=r] {data/beam_band_opt_s3_sc.dat} -- cycle;
\addplot[blue, forget plot, x filter/.expression={90-x}] table[x=theta, y=target] {data/beam.dat};
\draw[black!60, dashdotted, line width=0.4pt] (axis cs:131.0,0) -- (axis cs:131.0,1.35);
\draw[black!60, dashdotted, line width=0.4pt] (axis cs:99.0,0) -- (axis cs:99.0,1.35);
\draw[black!60, dashdotted, line width=0.4pt] (axis cs:69.9,0) -- (axis cs:69.9,1.35);
\draw[black!60, dashdotted, line width=0.4pt] (axis cs:41.4,0) -- (axis cs:41.4,1.35);
\end{polaraxis}
\end{tikzpicture}%
\label{fig:beam-g}}
\hfil
\subfloat[]{%
\begin{tikzpicture}
\begin{polaraxis}[
    width=0.24\textwidth, height=0.24\textwidth,
    xmin=0, xmax=180, ymin=0, ymax=1.35,
    xtick={0,45,90,135,180},
    xticklabels={$90^\circ$,$45^\circ$,$0^\circ$,$-45^\circ$,$-90^\circ$},
    ytick={0.5,1}, yticklabels={,$1$},
    grid=both, grid style={black!15},
    tick label style={font=\tiny},
    every axis plot/.append style={line width=0.6pt}
]
\addplot[draw=none, fill=orange!40, forget plot, x filter/.expression={90-x}] table[x=theta, y=r] {data/beam_band_nom_cm_sc.dat} -- cycle;
\addplot[draw=none, fill=red!30, forget plot, x filter/.expression={90-x}] table[x=theta, y=r] {data/beam_band_opt_cm_sc.dat} -- cycle;
\addplot[blue, forget plot, x filter/.expression={90-x}] table[x=theta, y=target] {data/beam.dat};
\draw[black!60, dashdotted, line width=0.4pt] (axis cs:131.0,0) -- (axis cs:131.0,1.35);
\draw[black!60, dashdotted, line width=0.4pt] (axis cs:99.0,0) -- (axis cs:99.0,1.35);
\draw[black!60, dashdotted, line width=0.4pt] (axis cs:69.9,0) -- (axis cs:69.9,1.35);
\draw[black!60, dashdotted, line width=0.4pt] (axis cs:41.4,0) -- (axis cs:41.4,1.35);
\end{polaraxis}
\end{tikzpicture}%
\label{fig:beam-h}}
\caption{Beampatterns under drift, when $N=16$ and $K=4$, with the user directions marked by dash-dot lines. Each shaded region is the band between the $5$th and $95$th percentile of the normalized amplitude at each angle over $300$ drift draws. Panels (a)--(c) and (e)--(g) use i.i.d. drift with $\sigma=0.01$, $0.03$, and $0.1$, and panels (d) and (h) common-mode drift with $\sigma=0.03$, for which the re-tuned realization is re-optimized for the common-mode objective. Panels (a)--(d) are the fully-connected \acs{MiLAC} with $d=82$, panels (e)--(h) the stem-connected one with $d=4$.}
\label{fig:beam}
\end{figure*}

As shown in Fig.~\ref{fig:sweep-sens}, for $N=64$ and $K=4$ the nominal sensitivity $S(\bv_{\mathrm{nom}})$ increases with the number of re-tunable components, from $566.7$ at the stem-connected \ac{MiLAC} to $673.7$ at the fully-connected one. It increases because every re-tunable component is an independent drift source in \eqref{eq:S}, while the components held fixed contribute none. The increase is only a factor of $1.19$, against a $4.5$-fold increase in the number of re-tunable components, because the components contribute unequally. By Lemma~\ref{lem:Jc}, $\|\Jm_c\|_F$ is proportional to the product of the norms of its antenna-port and \ac{RF}-port responses. Every component added along the chain joins two non-central antenna ports, so it reaches the \ac{RF} ports only through the $Q=7$ central ports. Its \ac{RF}-port response is accordingly weak, and the $516$ stem-connected components, $22\%$ of the total, account for $84\%$ of $S(\bv_{\mathrm{nom}})$. The attained sensitivity $S(\bv^\star)$ of Fig.~\ref{fig:sweep-star}, in contrast, falls sharply as the redundancy grows and rises again over the last two members. The robustness gain of Fig.~\ref{fig:sweep-gain} therefore rises from $3.4\times$ to $16.6\times$ and then changes by less than $2\%$. Both effects of Remark~\ref{rem:monotone} appear here: a larger admittance redundancy enlarges the tangent space and lowers the attained sensitivity, while every added component is itself subject to drift. Neither dominates throughout this chain, so the attained sensitivity is not monotone in the number of components.

\subsection{Beamforming under Drift}
\label{sec:res-beam}
\looseness=-1 The drift sensitivity is a mean-square measure. To see what it means for the radiated signal, we turn to the beampattern. In Fig.~\ref{fig:beam}, we report the beampattern under drift, that is, the power $\|\Fm^{\HH}\av(\theta)\|^2$ radiated toward angle $\theta$, summed over the $K$ streams. So that the main lobes are wide enough to be resolved on the page, this figure uses a reduced array with $N=16$ antennas. It keeps $K=4$ streams and the user directions of Section~\ref{sec:setup}, so $N_C=210$ and the stem-connected architecture holds $132$ components. In each panel, the blue curve is the drift-free beampattern, which every realization produces exactly. Each shaded region is the band between the $5$th and the $95$th percentile of the amplitude, that is, the square root of the beampattern normalized to its drift-free peak. The percentiles are taken separately at each angle over $300$ drift draws, shared between the nominal and the re-tuned realization. Each draw is zero-mean Gaussian with covariance $\sigma^2\Sigmam_g$, where $\sigma$ is the drift standard deviation and the unit-diagonal $\Sigmam_g$ equals $\Id$ under i.i.d. drift and \eqref{eq:cm} under common-mode drift. Figs.~\ref{fig:beam-a}--\ref{fig:beam-d} refer to the fully-connected \ac{MiLAC}, for which $d=82$, and Figs.~\ref{fig:beam-e}--\ref{fig:beam-h} to the stem-connected one, for which $d=4$.

Figs.~\ref{fig:beam-a}--\ref{fig:beam-c} and~\ref{fig:beam-e}--\ref{fig:beam-g} raise the i.i.d. drift level over $\sigma=0.01$, $0.03$, and $0.1$. As shown in the figures, both bands stay close to the drift-free beampattern at the lowest level. As $\sigma$ increases, the band of the nominal realization widens across the whole half-plane, its sidelobe levels rise, and its nulls are filled in. The band of the re-tuned realization widens less, and its sidelobe levels and nulls stay closer to their drift-free values. The advantage of re-tuning therefore grows with the drift level. It is also larger on the fully-connected \ac{MiLAC} than on the stem-connected one, consistent with the admittance redundancy available to each, $d=82$ against $d=4$. On this array, re-tuning reduces the sensitivity by $3.05\times$ in the former case and by $1.62\times$ in the latter.

Figs.~\ref{fig:beam-d} and~\ref{fig:beam-h} switch to common-mode drift, with the model \eqref{eq:cm} at $\alpha=1$ and $\sigma=0.03$. As shown in the figures, the bands no longer widen uniformly. To first order, the error is the fixed matrix $\Dm$ of Remark~\ref{rem:floorscope} scaled by the shared shift. Every draw therefore perturbs the beampattern in the same directions, and the band widens at the angles where the beampattern of $\Dm$ is largest. Since $\Dm$ depends on the realization, the nominal and re-tuned bands widen at different angles. Re-optimizing for the common-mode objective reduces $\|\Dm\|_F^2$ by $1.35\times$ on the fully-connected \ac{MiLAC} and $1.22\times$ on the stem-connected one, against the $3.05\times$ and $1.62\times$ available under i.i.d. drift. The bands narrow accordingly, but by less than under i.i.d. drift, so the common-mode distortion is reduced rather than removed, consistent with Remark~\ref{rem:floorscope}.

\subsection{Correlated Drift and the Common-Mode Floor}
\label{sec:res-corr}
\begin{figure}[t]
\centering
\begin{tikzpicture}
\begin{axis}[
    width=0.97\linewidth, height=5.2cm,
    xlabel={Component correlation $\alpha$},
    ylabel={Parts of \eqref{eq:split}},
    xmin=0, xmax=1, ymode=log, ymin=20, ymax=16000,
    grid=both, grid style={black!12},
    legend style={font=\scriptsize, at={(0.42,0.68)}, anchor=north west, draw=black!30, fill=white, fill opacity=0.92, text opacity=1},
    legend columns=1, legend cell align={left},
    tick label style={font=\scriptsize}, label style={font=\small},
    every axis plot/.append style={line width=0.8pt, mark size=1.8pt}
]
\pgfplotstableread{data/noniid.dat}\noniidtbl
\pgfplotstablegetelem{0}{Dnorm2}\of\noniidtbl \let\Dnomlvl\pgfplotsretval
\pgfplotstablegetelem{0}{S}\of\noniidtbl \let\Snomlvl\pgfplotsretval
\addplot[orange!85!black, densely dashed, no marks, domain=0:1] {\Dnomlvl};
\addlegendentry{$\|\Dm(\bv_{\mathrm{nom}})\|_F^2$, Nominal}
\addplot[orange!85!black, mark=triangle*, skip coords between index={0}{1}] table[x=alpha, y=Dnorm2] {data/noniid.dat};
\addlegendentry{$\|\Dm(\bv^\star)\|_F^2$, Re-tuned}
\addplot[teal!70!black, densely dashed, no marks, domain=0:1] {\Snomlvl};
\addlegendentry{$S(\bv_{\mathrm{nom}})$, Nominal}
\addplot[teal!70!black, mark=o, mark options={fill=white}, skip coords between index={0}{1}] table[x=alpha, y=S] {data/noniid.dat};
\addlegendentry{$S(\bv^\star)$, Re-tuned}
\end{axis}
\end{tikzpicture}
\caption{Correlated drift on the fully-connected \acs{MiLAC}, when $N=64$ and $K=4$. The two parts of the objective \eqref{eq:split} are plotted separately, dashed at the nominal realization and with markers at the realization Algorithm~\ref{alg:main} attains for the objective at that $\alpha$.}
\label{fig:noniid}
\end{figure}
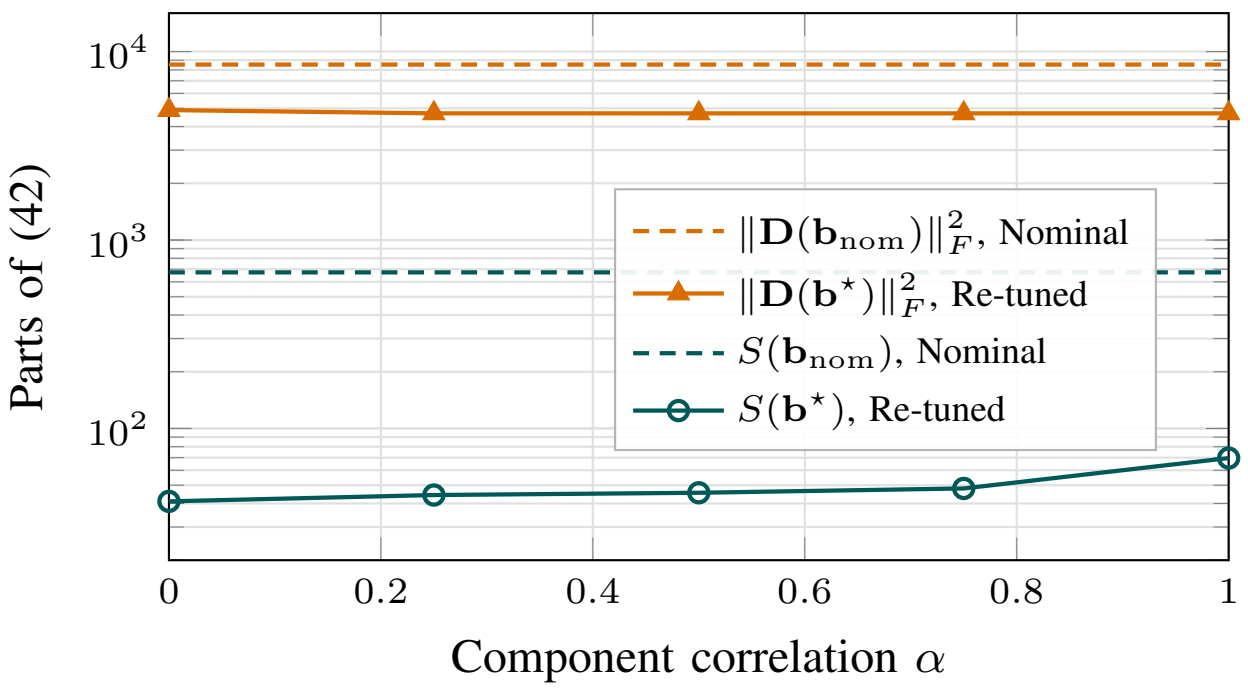

Finally, to evaluate the general objective $\Tr(\Sigmam_g\Gm)$ of Proposition~\ref{prop:S}, we adopt the common-mode model \eqref{eq:cm}, which interpolates from i.i.d. drift at $\alpha=0$ to a fully shared driver at $\alpha=1$. The objective splits exactly, since
\begin{equation}
\label{eq:split}
\Tr(\Sigmam_g\Gm)=(1-\alpha)S+\alpha\|\Dm\|_F^2,\qquad \Dm=\sum_{c\in\Cset}\Jm_c,
\end{equation}
using $\Tr(\Gm)=S$ and $\sum_{a,c}[\Gm]_{a,c}=\|\Dm\|_F^2$. In Fig.~\ref{fig:noniid}, we sweep $\alpha$ on the fully-connected \ac{MiLAC}, where $N=64$ and $K=4$, and report the two parts of \eqref{eq:split} separately, since the objective itself is their $\alpha$-weighted combination. For each $\alpha$, we run Algorithm~\ref{alg:main} on the corresponding objective. We plot the two parts at the realization it attains, with markers, against their values at the nominal realization, as dashed lines. As shown in the figure, at $\alpha=0$ the i.i.d. part falls from $673.7$ to $41.04$, the factor of $16.4$ of Section~\ref{sec:res-conv}, and across the sweep it falls by a factor between $9.7$ and $16.4$. The common-mode part, in contrast, falls from $8535$ only to about $4702$, and stays within $4.1\%$ of that level at every $\alpha$. The two parts therefore respond differently to re-tuning: the common-mode part stops at a positive value that no weighting of the objective reduces further, in agreement with Remark~\ref{rem:floorscope}.

\section{Conclusion}
\label{sec:conclusion}
This paper studied how hardware drift degrades \ac{MiLAC}-aided beamforming and how to reduce the degradation. We modeled drift on the tunable susceptances, showed that each component adds a term of rank at most one to the first-order beamformer error, and obtained its mean squared value in closed form for any drift covariance. This error depends on the realization and not on the beamformer alone. A \ac{MiLAC} with more components than target conditions admits many realizations of the same beamformer, so the drift sensitivity can be lowered without changing the beamformer. We did so with a projected-gradient algorithm that keeps every iterate a realization of the target to a prescribed tolerance and never increases the sensitivity. We extended the closed-form gradient to correlated drift and proved that a shift shared by all components connected to ground leaves an error whose lower bound depends only on the target. Numerically, re-tuning lowered the drift sensitivity by a factor of $16.4$ on a fully-connected \ac{MiLAC} with $64$ antennas and $4$ data streams. The gain rose with the admittance redundancy and then changed little. On a reduced array, the re-tuned realization kept the beampattern closer to its drift-free shape than the nominal realization once the drift was large enough to distort it. Under correlated drift, re-tuning still lowered the i.i.d. part of the objective by a factor of at least $9.7$, whereas the common-mode part settled at a positive floor.

Several directions extend this work. Practical hardware is bounded and discrete~\cite{Zhang2026SCMiLAC}, which makes the realization set finite and calls for a discrete search rather than a smooth descent. The measurements collected for channel estimation~\cite{ZhangEstimation,ZhangQ2026CEBF} could also be used to identify the realized susceptances and re-tune against the drift that actually occurred, instead of against its statistics alone.

\clearpage
\appendices

\section{Proofs of Lemma~\ref{lem:Jc} and Proposition~\ref{prop:S}}
\label{app:sens}
\begin{IEEEproof}[Proof of Lemma~\ref{lem:Jc}]
Since $\Mm^{-1}$ is symmetric, $\vvv_c^{\TT}\Mm^{-1}=(\Mm^{-1}\vvv_c)^{\TT}=\wv_c^{\TT}$, so $\Mm^{-1}\Gammam_c\Mm^{-1}=\wv_c\wv_c^{\TT}$ and \eqref{eq:dFsum} becomes
\begin{equation}
\label{eq:pfJc}
\Jm_c=-2jY_0\big[\wv_c\wv_c^{\TT}\big]_{\Oset,\Iset}=-2jY_0\,(\wv_c)_{\Oset}(\wv_c)_{\Iset}^{\TT},
\end{equation}
which is \eqref{eq:Jc}. An outer product of two vectors has rank one when both are nonzero and rank zero otherwise.
\end{IEEEproof}

\begin{IEEEproof}[Proof of Proposition~\ref{prop:S}]
By \eqref{eq:dFsum} and the reality of the $g_c$,
\begin{equation}
\label{eq:pf1a}
\|\delta\Fm\|_F^2=\sum_{a,c}g_ag_c\langle\Jm_a,\Jm_c\rangle_F .
\end{equation}
Taking expectations and using $\mathbb{E}\{g_ag_c\}=[\Sigmam_g]_{a,c}$ gives
\begin{equation}
\label{eq:pf1b}
\mathbb{E}\{\|\delta\Fm\|_F^2\}=\sum_{a,c}[\Sigmam_g]_{a,c}\langle\Jm_a,\Jm_c\rangle_F .
\end{equation}
The left side and $\Sigmam_g$ are real, so only the real part of each inner product survives, and by symmetry of $\Sigmam_g$,
\begin{equation}
\label{eq:pf1c}
\mathbb{E}\{\|\delta\Fm\|_F^2\}=\sum_{a,c}[\Sigmam_g]_{a,c}[\Gm]_{a,c}=\Tr(\Sigmam_g\Gm).
\end{equation}
Symmetry of $\Gm$ follows from $\langle\Jm_c,\Jm_a\rangle_F=\overline{\langle\Jm_a,\Jm_c\rangle_F}$, and positive semidefiniteness from
\begin{equation}
\label{eq:pf1d}
\uv^{\TT}\Gm\uv=\Big\|\sum_{c\in\Cset}u_c\Jm_c\Big\|_F^2\ge0
\quad\text{for real }\uv.
\end{equation}
Setting $\Sigmam_g=\sigma^2\Id$ leaves the diagonal $\sigma^2\sum_c\|\Jm_c\|_F^2$, and Lemma~\ref{lem:Jc} with $\|\mathbf{x}\mathbf{y}^{\TT}\|_F=\|\mathbf{x}\|\|\mathbf{y}\|$ gives \eqref{eq:S}.
\end{IEEEproof}

\section{Proofs of Propositions~\ref{prop:grad} and~\ref{prop:corrgrad}}
\label{app:grad}
\begin{IEEEproof}[Proof of Proposition~\ref{prop:grad}]
Write $\Xm_c\triangleq[\Am\Gammam_c\Am]_{\Oset,\Iset}$, so that $\Jm_c=-2jY_0\Xm_c$ by \eqref{eq:dFsum} and $S=4Y_0^2\sum_c\|\Xm_c\|_F^2$ by \eqref{eq:S}. Using $\mathrm{d}\|\Xm_c\|_F^2=2\Real\{\langle\Xm_c,\mathrm{d}\Xm_c\rangle_F\}$, the product rule and the differential $\mathrm{d}\Am=-\Am(\mathrm{d}\Mm)\Am=-j\Am\,\mathrm{d}\Bm\,\Am$,
\begin{equation}
\label{eq:dXc}
\mathrm{d}\Xm_c=\big[\mathrm{d}\Am\,\Gammam_c\Am+\Am\Gammam_c\,\mathrm{d}\Am\big]_{\Oset,\Iset}.
\end{equation}
Embed $\Xm_c$ into a $P\times P$ matrix that vanishes outside the $(\Oset,\Iset)$ block, $\Wm_c=\Pm_{\Oset}^{\TT}\Xm_c\Pm_{\Iset}$, which agrees with the definition of $\Wm_c$ in Proposition~\ref{prop:grad} by the reduction below. For any $\mathbf{Y}\in\mathbb{C}^{P\times P}$,
\begin{equation}
\label{eq:embed}
\langle\Xm_c,[\mathbf{Y}]_{\Oset,\Iset}\rangle_F
=\Tr(\Xm_c^{\HH}\Pm_{\Oset}\mathbf{Y}\Pm_{\Iset}^{\TT})
=\langle\Wm_c,\mathbf{Y}\rangle_F,
\end{equation}
by the cyclic property of the trace. Applying \eqref{eq:embed} to \eqref{eq:dXc} and collecting $\mathrm{d}\Am$ to the right,
\begin{align}
\langle\Xm_c,\mathrm{d}\Xm_c\rangle_F&=\Tr(\Km_c\,\mathrm{d}\Am),\nonumber\\
\Km_c&\triangleq\Gammam_c\Am\Wm_c^{\HH}+\Wm_c^{\HH}\Am\Gammam_c .
\label{eq:Kc}
\end{align}
Substituting $\mathrm{d}\Am=-j\Am\,\mathrm{d}\Bm\,\Am$ and using cyclicity once more gives
\begin{equation}
\label{eq:pfPsi}
\langle\Xm_c,\mathrm{d}\Xm_c\rangle_F=-j\Tr(\Psim_c\,\mathrm{d}\Bm),\qquad
\Psim_c\triangleq\Am\Km_c\Am .
\end{equation} Since $\mathrm{d}\Bm$ is real, writing $\Psim_c=\Real\{\Psim_c\}+j\Imag\{\Psim_c\}$ gives $\Real\big\{-j\Tr(\Psim_c\mathrm{d}\Bm)\big\}=\Tr\big(\Imag\{\Psim_c\}\,\mathrm{d}\Bm\big)$. Every admissible perturbation $\mathrm{d}\Bm=\sum_c\Gammam_c\,\mathrm{d}b_c$ is symmetric by \eqref{eq:Bb}, although $\Imag\{\Psim_c\}$ in general is not. For a symmetric $\mathrm{d}\Bm$, the trace coincides with the Frobenius inner product, $\Tr(\Xm\,\mathrm{d}\Bm)=\langle\Xm,\mathrm{d}\Bm\rangle_F$ for any real $\Xm$. Summing over components therefore yields $\mathrm{d}S=\langle\nabla_{\Bm}S,\mathrm{d}\Bm\rangle_F$ for all symmetric $\mathrm{d}\Bm$, with $\nabla_{\Bm}S$ as in \eqref{eq:gradB} and $\Psim_c$ as in \eqref{eq:compact}. This restriction does not affect \eqref{eq:gradb}, because its quadratic form depends only on the symmetric part of its matrix argument. Setting $\mathrm{d}\Bm=\Gammam_c\,\mathrm{d}b_c$ gives \eqref{eq:gradb}.

It remains to reduce $\Psim_c$ to \eqref{eq:psirank1}. By Lemma~\ref{lem:Jc}, $\Xm_c=(\wv_c)_{\Oset}(\wv_c)_{\Iset}^{\TT}$, so
$\Wm_c=\Pm_{\Oset}^{\TT}(\wv_c)_{\Oset}(\wv_c)_{\Iset}^{\TT}\Pm_{\Iset}=\widehat{\wv}_{c,\Oset}\widehat{\wv}_{c,\Iset}^{\TT}$
with $\widehat{\wv}_{c,\Oset}$ and $\widehat{\wv}_{c,\Iset}$ as defined in Proposition~\ref{prop:grad}, hence $\Wm_c^{\HH}=\widehat{\wv}_{c,\Iset}^{\,*}\big(\widehat{\wv}_{c,\Oset}^{\,*}\big)^{\TT}$. Using $\Gammam_c=\vvv_c\vvv_c^{\TT}$, $\Am\vvv_c=\wv_c$ and the symmetry of $\Am$, which gives $\vvv_c^{\TT}\Am=\wv_c^{\TT}$,
\begin{align}
\Gammam_c\Am\Wm_c^{\HH}
&=\big(\wv_c^{\TT}\widehat{\wv}_{c,\Iset}^{\,*}\big)\,\vvv_c\big(\widehat{\wv}_{c,\Oset}^{\,*}\big)^{\TT},\\
\Wm_c^{\HH}\Am\Gammam_c
&=\big(\big(\widehat{\wv}_{c,\Oset}^{\,*}\big)^{\TT}\wv_c\big)\,\widehat{\wv}_{c,\Iset}^{\,*}\vvv_c^{\TT}.
\end{align}
The two scalars are real and nonnegative, because $\widehat{\wv}_{c,\Iset}$ agrees with $\wv_c$ on $\Iset$ and vanishes elsewhere,
\begin{align}
\wv_c^{\TT}\widehat{\wv}_{c,\Iset}^{\,*}&=\sum_{i\in\Iset}[\wv_c]_i\overline{[\wv_c]_i}=\|(\wv_c)_{\Iset}\|^2,\\
\big(\widehat{\wv}_{c,\Oset}^{\,*}\big)^{\TT}\wv_c&=\|(\wv_c)_{\Oset}\|^2 .
\end{align} Therefore
\begin{equation}
\Km_c=\|(\wv_c)_{\Iset}\|^2\,\vvv_c\big(\widehat{\wv}_{c,\Oset}^{\,*}\big)^{\TT}
+\|(\wv_c)_{\Oset}\|^2\,\widehat{\wv}_{c,\Iset}^{\,*}\vvv_c^{\TT},
\end{equation}
and multiplying by $\Am$ on both sides, again with $\Am\vvv_c=\wv_c$, $\vvv_c^{\TT}\Am=\wv_c^{\TT}$ and $\big(\widehat{\wv}_{c,\Oset}^{\,*}\big)^{\TT}\Am=\big(\Am\widehat{\wv}_{c,\Oset}^{\,*}\big)^{\TT}$, gives \eqref{eq:psirank1}. Each term needs one matrix-vector product with $\Am$, so $\Psim_c$ costs $O(P^2)$.
\end{IEEEproof}

\begin{IEEEproof}[Proof of Proposition~\ref{prop:corrgrad}]
By \eqref{eq:general} and $\langle\Jm_a,\Jm_c\rangle_F=4Y_0^2\langle\Xm_a,\Xm_c\rangle_F$, the correlated objective is $S_{\Sigmam}=4Y_0^2\sum_{a,c}[\Sigmam_g]_{a,c}\Real\{\langle\Xm_a,\Xm_c\rangle_F\}$. Differentiating, using the symmetry of $\Sigmam_g$ and relabeling the pair sum,
\begin{equation}
\label{eq:pfcorr}
\mathrm{d}S_{\Sigmam}=8Y_0^2\sum_{a,c}[\Sigmam_g]_{a,c}\Real\{\langle\Xm_a,\mathrm{d}\Xm_c\rangle_F\} .
\end{equation}
The derivation of \eqref{eq:Kc}--\eqref{eq:pfPsi} never uses the identity of the left argument of the inner product: replacing $\Xm_c$ by $\Xm_a$ in the embedding identity \eqref{eq:embed} and summing over $a$ with the weights $[\Sigmam_g]_{a,c}$ replaces $\Wm_c$ by the aggregate $\overline{\Wm}_c$ of \eqref{eq:Wbar}, since $\Wm_a=\widehat{\wv}_{a,\Oset}\widehat{\wv}_{a,\Iset}^{\TT}$ as shown above. Collecting $\mathrm{d}\Am$ therefore gives $\overline{\Km}_c=\Gammam_c\Am\overline{\Wm}_c^{\HH}+\overline{\Wm}_c^{\HH}\Am\Gammam_c$ and $\overline{\Psim}_c=\Am\overline{\Km}_c\Am$. The reduction follows the two-term computation above: with $\Am\vvv_c=\wv_c$ and $\vvv_c^{\TT}\Am=\wv_c^{\TT}$,
\begin{align}
\Am\Gammam_c\Am\overline{\Wm}_c^{\HH}\Am&=\wv_c\big(\Am\overline{\Wm}_c^{*}\wv_c\big)^{\TT},\\
\Am\overline{\Wm}_c^{\HH}\Am\Gammam_c\Am&=\big(\Am\overline{\Wm}_c^{\HH}\wv_c\big)\wv_c^{\TT},
\end{align}
which is \eqref{eq:corrrank1}. The reality of $\mathrm{d}\Bm$ and the symmetric-perturbation identification apply unchanged.
\end{IEEEproof}

\section{Convergence of Algorithm~\ref{alg:main}}
\label{app:conv}
Assume that at every iteration the loop of steps~7--11 ends with an accepted trial, that is, that some trial point passes both tests of step~10 within the correction budget $n_{\mathrm{GN}}$, so that step~12 is never taken. Two properties then hold, and a third under one further assumption.

First, the iterates realize the target to the tolerance $\tau$: $\|\rv(\bv^{(t)})\|\le\tau$ for every $t$. This follows from step~10, which rejects any trial whose residual exceeds $\tau$.

Second, the objective is monotone: the Armijo test of step~10 admits an iterate only if
\begin{equation}
\label{eq:armijodec}
S(\bv^{(t+1)})\le S(\bv^{(t)})-c_1\hat\mu_t\|\Pm_{\Tsp}\nabla_{\bv}S(\bv^{(t)})\|^2,
\end{equation}
where $\hat\mu_t$ is the step size accepted at iteration $t$ after the halvings of step~10, so $S(\bv^{(t)})$ is non-increasing.

Third, the iterates approach stationarity. Suppose the accepted steps satisfy $\hat\mu_t\ge\mu_{\min}>0$. Summing \eqref{eq:armijodec} over $t=0,\dots,T-1$ and using $S(\bv)\ge0$ from \eqref{eq:S} gives
\begin{align}
\label{eq:pfsum}
c_1\mu_{\min}\sum_{t<T}\|\Pm_{\Tsp}\nabla_{\bv}S(\bv^{(t)})\|^2&\le S(\bv^{(0)})-S(\bv^{(T)})\nonumber\\
&\le S(\bv^{(0)}).
\end{align}
The partial sums are bounded and the summands nonnegative, so the series converges and its terms vanish, $\|\Pm_{\Tsp}\nabla_{\bv}S(\bv^{(t)})\|\to0$. Let $\bar\bv$ be an accumulation point of $\{\bv^{(t)}\}$ at which submersivity holds. Near $\bar\bv$ the projector $\Pm_{\Tsp}$ depends continuously on $\bv$, so $\Pm_{\Tsp}\nabla_{\bv}S=\zerov$ at $\bar\bv$, and $\|\rv(\bar\bv)\|\le\tau$ by continuity of $\rv$. At a point that realizes the target exactly, this condition places the gradient normal to the tangent space, so no feasible descent direction remains. Every such accumulation point therefore satisfies the first-order stationarity condition of \eqref{eq:P} and realizes the target to the tolerance $\tau$. The same summation also bounds the smallest squared stationarity measure over the first $T$ iterations,
\begin{equation}
\label{eq:rate}
\min_{t<T}\ \|\Pm_{\Tsp}\nabla_{\bv}S\|^2\le \frac{S(\bv^{(0)})}{c_1\mu_{\min}T}.
\end{equation}

These are the standard guarantees of Riemannian descent. That every accumulation point is stationary is the known convergence result for retraction-based gradient methods \cite{AbsilBook2008}, and \eqref{eq:rate} is the $O(1/T)$ rate of \cite{Boumal2019Rates}, obtained there by the same telescoping argument under a lower bound on the objective and a sufficient-decrease condition. Both hold here, through $S(\bv)\ge0$ and the Armijo test \eqref{eq:armijodec} with $\hat\mu_t\ge\mu_{\min}$.

The step-size assumption $\hat\mu_t\ge\mu_{\min}$ supplies the sufficient-decrease property that the summation requires. For a backtracking line search on a manifold it is not needed as a separate hypothesis: it follows from a Lipschitz-type condition on the pullbacks of the objective to the tangent spaces, that is, on $S$ composed with the retraction \cite{Boumal2019Rates}. In Algorithm~\ref{alg:main}, the retraction is the Gauss--Newton correction \eqref{eq:retract}, interleaved with the line search, and we do not verify that condition for the resulting composite iteration. We therefore state $\hat\mu_t\ge\mu_{\min}$ as an assumption rather than deriving it. The runs in Section~\ref{sec:numerics} are consistent with it. Since \eqref{eq:P} is nonconvex, we claim only stationarity. Every run in Section~\ref{sec:numerics} stops at a finite iteration, so the values reported there are the objective at approximately stationary points.

\section{Proof of Proposition~\ref{prop:floor}}
\label{app:floor}
Setting $\delta\Bm=\xi\Id$ in \eqref{eq:dF} gives
\begin{equation}
\label{eq:pfdFcm}
\delta\Fm=-2j\xi Y_0\big[\Am^2\big]_{\Oset,\Iset},
\end{equation}
with $\Am=\Mm^{-1}$. From \eqref{eq:cayley}, $\Am=(\Thetam+\Id)/(2Y_0)$, so
\begin{equation}
\label{eq:Asq}
\Am^2=\frac{\Thetam^2+2\Thetam+\Id}{4Y_0^2}.
\end{equation}
Write $\Thetam_{\Oset\Iset}\triangleq[\Thetam]_{\Oset,\Iset}=\Fm_\star$ and similarly $\Thetam_{\Iset\Iset}$ and $\Thetam_{\Oset\Oset}$. Because $\Iset$ and $\Oset$ partition the ports, block multiplication gives
\begin{equation}
\label{eq:pfblock}
[\Thetam^2]_{\Oset,\Iset}=\Thetam_{\Oset\Iset}\Thetam_{\Iset\Iset}+\Thetam_{\Oset\Oset}\Thetam_{\Oset\Iset},
\end{equation}
and $[\Id]_{\Oset,\Iset}=\zerov$. Substituting into \eqref{eq:Asq},
\begin{equation}
\label{eq:AsqBlock}
[\Am^2]_{\Oset,\Iset}=\frac{\Fm_\star\Thetam_{\Iset\Iset}+\Thetam_{\Oset\Oset}\Fm_\star+2\Fm_\star}{4Y_0^2}.
\end{equation}
Unitarity of $\Thetam$ gives $\Thetam_{\Iset\Iset}^{\HH}\Thetam_{\Iset\Iset}+\Thetam_{\Oset\Iset}^{\HH}\Thetam_{\Oset\Iset}=\Id_K$, that is
\begin{equation}
\label{eq:pfTII}
\Thetam_{\Iset\Iset}^{\HH}\Thetam_{\Iset\Iset}=\Id_K-\Fm_\star^{\HH}\Fm_\star,\ \
\|\Thetam_{\Iset\Iset}\|_2=\sqrt{1-\sigma_{\min}^2(\Fm_\star)},
\end{equation}
where the largest eigenvalue of $\Id_K-\Fm_\star^{\HH}\Fm_\star$ is $1-\sigma_{\min}^2(\Fm_\star)$, which is nonnegative because $\|\Fm_\star\|_2\le1$. Also $\|\Thetam_{\Oset\Oset}\|_2\le1$, being a block of a unitary matrix. By the triangle inequality and the bounds $\|\Xm\mathbf{Y}\|_F\le\|\Xm\|_2\|\mathbf{Y}\|_F$ and $\|\Xm\mathbf{Y}\|_F\le\|\Xm\|_F\|\mathbf{Y}\|_2$ \cite{HornJohnson2013},
\begin{align}
&\|\Fm_\star\Thetam_{\Iset\Iset}+\Thetam_{\Oset\Oset}\Fm_\star+2\Fm_\star\|_F \nonumber\\
&\quad\ge 2\|\Fm_\star\|_F-\|\Fm_\star\Thetam_{\Iset\Iset}\|_F-\|\Thetam_{\Oset\Oset}\Fm_\star\|_F \nonumber\\
&\quad\ge \|\Fm_\star\|_F\big(1-\sqrt{1-\sigma_{\min}^2(\Fm_\star)}\big).
\end{align}
Since $\|\delta\Fm\|_F=2|\xi|Y_0\|[\Am^2]_{\Oset,\Iset}\|_F$, combining with \eqref{eq:AsqBlock} gives \eqref{eq:floor}. The right side involves only $\Fm_\star$ and the constants $\xi$ and $Y_0$, so it takes the same value at every realization. It vanishes exactly when $\sigma_{\min}(\Fm_\star)=0$, that is, when $\Fm_\star$ is rank deficient, and is strictly positive otherwise.

\end{document}